\documentclass[12pt]{article}
\usepackage[margin=0.9in]{geometry}
\usepackage[T1]{fontenc}
\usepackage{newpxtext}

\usepackage{mathtools}
\mathtoolsset{showonlyrefs}
\usepackage{newpxmath}
\usepackage{booktabs}
\usepackage{enumitem}
\usepackage{microtype}
\usepackage{bm}
\usepackage[numbers,square,sort&compress]{natbib}
\bibpunct{[}{]}{,}{n}{}{,}

\usepackage[dvipsnames]{xcolor}
\usepackage{tabularx}
\usepackage{graphicx}
\usepackage{caption}
\usepackage{float}
\usepackage{placeins}
\usepackage{pdflscape}

\usepackage{setspace}
\usepackage{titlesec}
\usepackage{titletoc}

\titleformat{\section}{\normalfont\large\bfseries}{\thesection}{1em}{}

\usepackage{afterpage}

\floatstyle{ruled}
\newfloat{algorithm}{tbp}{loa}
\floatname{algorithm}{Algorithm}

\usepackage{hyperref}
\hypersetup{
  colorlinks = true,
  linkcolor = blue,
  citecolor = blue,
  urlcolor = blue
}

\usepackage{siunitx}
\usepackage{ragged2e}
\newcommand{\TableHeading}[1]{{\bfseries\boldmath #1}}
\let\oldeqref\eqref
\renewcommand{\eqref}[1]{%
  \begingroup
  \hypersetup{linkcolor=red}%
  \oldeqref{#1}%
  \endgroup
}

\usepackage{doi}

\usepackage{orcidlink}

\usepackage{fancyhdr}
\usepackage{lastpage}


\newcommand{\E}{\mathbb{E}}

\newcommand{\Normal}{\mathcal{N}}

\newcommand{\ManuscriptTitle}{Reference-based multiple imputation for semicontinuous longitudinal outcomes}

\newcommand{\AuthorBlock}{
Divan Aristo Burger\,\orcidlink{0000-0001-8096-6371}$^{1,2,*}$
}

\newcommand{\AffiliationBlock}{
\begin{tabularx}{\textwidth}{@{}r@{\hspace{0.4em}}X@{}}
$^{1}$ & Cytel Inc., Waltham, MA, USA\\
$^{2}$ & Department of Mathematical Statistics and Actuarial Science, University of the Free State, Bloemfontein, South Africa
\end{tabularx}
}

\newcommand{\CorrespondingAuthor}{
\begin{tabularx}{\textwidth}{@{}r@{\hspace{0.4em}}X@{}}
$^{*}$ & Corresponding author: Divan A. Burger, Cytel Inc., 1050 Winter Street, Waltham, MA 02451, USA. Email: \href{mailto:divanaburger@gmail.com}{\texttt{divanaburger@gmail.com}}
\end{tabularx}
}

\newcommand{\SimReplicates}{300}
\newcommand{\SimTotalFits}{1200}
\newcommand{\SimFlaggedFits}{0}
\newcommand{\SimFailedFits}{0}
\newcommand{\SimMaxRhat}{1.035}
\newcommand{\SimMinBulkEss}{400}
\newcommand{\SimMinTailEss}{411}
\newcommand{\SimRetainedDrawsMin}{4000}
\newcommand{\SimRetainedDrawsMax}{8000}
\newcommand{\SimPointMcseFractionMax}{1.8}
\newcommand{\SimVarianceMcseFractionMax}{1.6}
\newcommand{\SimParameterCoverageMin}{91.0}
\newcommand{\SimParameterCoverageMax}{96.7}

\newcommand{\SimCompleteCoverageMin}{92.7}
\newcommand{\SimCompleteCoverageMax}{97.0}
\newcommand{\SimIncompleteCoverageMin}{97.3}
\newcommand{\SimIncompleteCoverageMax}{100.0}
\newcommand{\SimJtwoRVarianceRatioMin}{3.15}
\newcommand{\SimJtwoRVarianceRatioMax}{6.04}
\newcommand{\SimCoverageMcseNominal}{1.3}

\newcommand{\SimMatchedBiasAbsoluteMax}{0.009}
\newcommand{\SimTruthMcseMax}{0.000126}

\newcommand{\SimBiasMinMone}{-0.008}
\newcommand{\SimBiasMaxMone}{-0.005}

\newcommand{\SimContinuationBiasMone}{-0.006}
\newcommand{\SimContinuationBiasMcseMone}{0.008}

\newcommand{\SimBiasMinMtwo}{-0.009}
\newcommand{\SimBiasMaxMtwo}{-0.004}

\newcommand{\SimBiasMinMthree}{-0.004}
\newcommand{\SimBiasMaxMthree}{0.000}

\newcommand{\SimTruthContinuation}{-0.157}

\newcommand{\SimBorrowingWhenContinuationBiasMtwo}{0.069}
\newcommand{\SimBorrowingWhenContinuationMcseMtwo}{0.005}
\newcommand{\SimContinuationWhenBorrowingBiasMtwo}{-0.082}
\newcommand{\SimContinuationWhenBorrowingMcseMtwo}{0.007}
\newcommand{\SimBorrowingWhenContinuationBiasMthree}{0.097}

\newcommand{\SimContinuationWhenBorrowingBiasMthree}{-0.098}

\newcommand{\PrimaryContinuationEstimate}{-158.1}

\newcommand{\PrimaryAbstinenceReferenceEstimate}{-77.7}

\newcommand{\PrimaryPositiveReferenceEstimate}{-89.1}

\newcommand{\PrimaryJumpToReferenceEstimate}{1.4}

\newcommand{\MaximumPointMcsePercent}{1.23}
\newcommand{\MaximumVarianceMcsePercent}{1.51}
\newcommand{\MaximumRbmiRhat}{1.0037}
\newcommand{\MinimumRbmiBulkEss}{1793}
\newcommand{\MinimumRbmiTailEss}{5031}
\newcommand{\CompletionsPerRule}{32000}
\newcommand{\MaximumFitRhat}{1.0112}
\newcommand{\MinimumFitBulkEss}{483}
\newcommand{\MinimumFitTailEss}{789}
\newcommand{\ApplicationChains}{4}
\newcommand{\ApplicationDrawsPerChain}{8000}
\newcommand{\ApplicationMonitoredQuantities}{38}
\newcommand{\ApplicationPredictiveSummaries}{75}
\newcommand{\ApplicationPredictiveWithin}{75}
\newcommand{\ApplicationAbstinenceOddsRatioMedian}{1.89}
\newcommand{\ApplicationAbstinenceOddsRatioLower}{0.92}
\newcommand{\ApplicationAbstinenceOddsRatioUpper}{3.98}
\newcommand{\ApplicationPositiveMeanRatioMedian}{0.92}
\newcommand{\ApplicationPositiveMeanRatioLower}{0.70}
\newcommand{\ApplicationPositiveMeanRatioUpper}{1.19}
\newcommand{\ApplicationAdjacentCorrelationMedian}{0.85}
\newcommand{\ApplicationAdjacentCorrelationLower}{0.80}
\newcommand{\ApplicationAdjacentCorrelationUpper}{0.89}
\newcommand{\ApplicationFinalTailObserved}{2202}
\newcommand{\ApplicationFinalTailMedian}{3126}
\newcommand{\ApplicationFinalTailLower}{1963}
\newcommand{\ApplicationFinalTailUpper}{5259}

\newcommand{\MainAbstractText}{
Semicontinuous longitudinal outcomes combine a probability mass at zero with continuous positive values. Sensitivity assumptions for missing outcomes may differ between the probability of a zero response and the amount when positive. We develop reference-based multiple imputation with separate models for these components and a Gaussian copula to describe dependence between repeated measurements. Two borrowing weights allow treatment effects to be retained or reduced separately in the two components at specified missing visits. The framework includes continuation of the treatment effects, borrowing for either component alone, and replacement of both components by the corresponding distributions in the reference group. Imputation conditions on observed histories and preserves all retained observations. Bayesian data augmentation accommodates the mixed outcome distribution, and a single posterior fitted to the observed data supports all sensitivity rules. We derive the conditional imputation distribution and its ordering properties. Treatment contrasts estimated from the completed datasets are combined using Rubin's rules. Simulations showed modest bias relative to empirical variability under matched imputation assumptions, with conservative Rubin intervals. In EXALT, reference borrowing attenuated the estimated difference in alcohol consumption, with all intervals including zero. The framework makes assumptions about zero responses and positive amounts explicit and allows their implications for inference to be examined separately.
}

\newcommand{\KeywordBlock}{\begin{tabularx}{\textwidth}{@{}l@{\hspace{0.5em}}X@{}}
\textbf{Keywords:} & semicontinuous outcomes; Gaussian copula; longitudinal data; missing data; reference-based multiple imputation; sensitivity analysis
\end{tabularx}}

\newcommand{\MainTitlePageContent}{
\noindent\textbf{Abstract}

\vspace{0.25cm}

\noindent\ignorespaces\MainAbstractText

\vspace{0.5cm}

\KeywordBlock
}

\newcommand{\MakeManuscriptTitlePage}[2]{
\begin{titlepage}
\thispagestyle{empty}

{\large\bfseries\hyphenpenalty=10000 #1\par}

\vspace{0.5cm}

\rule{\textwidth}{0.4pt}

\vspace{0.6cm}

{\normalsize \AuthorBlock\par}

\vspace{0.55cm}

\begin{minipage}{\textwidth}
{\small \AffiliationBlock\par}
\end{minipage}

\vspace{0.45cm}

\begin{minipage}{\textwidth}
{\normalsize \CorrespondingAuthor\par}
\end{minipage}

\vspace{0.5cm}

\begin{minipage}{\textwidth}
#2
\end{minipage}

\end{titlepage}
\newpage
}

\newcommand{\SupplementaryContents}{%
{\large\bfseries Contents\par}
\medskip
\printcontents[supplement]{}{1}{\setcounter{tocdepth}{2}}%
}

\makeatletter
\newcommand{\StartSupplementaryMaterial}{%
\clearpage
\startcontents[supplement]
\setcounter{section}{0}
\setcounter{subsection}{0}
\setcounter{subsubsection}{0}
\setcounter{figure}{0}
\setcounter{table}{0}
\setcounter{algorithm}{0}
\setcounter{equation}{0}
\renewcommand{\thesection}{S\arabic{section}}
\renewcommand{\thefigure}{S\arabic{figure}}
\renewcommand{\thetable}{S\arabic{table}}
\renewcommand{\thealgorithm}{S\arabic{algorithm}}
\renewcommand{\theequation}{S\arabic{equation}}
\let\Hy@chapapp\Hy@chapterstring
\renewcommand{\theHsection}{supplement.\arabic{section}}
\renewcommand{\theHsubsection}{\theHsection.\arabic{subsection}}
\renewcommand{\theHsubsubsection}{\theHsubsection.\arabic{subsubsection}}
\renewcommand{\theHfigure}{supplement.\arabic{figure}}
\renewcommand{\theHtable}{supplement.\arabic{table}}
\def\theHalgorithm{supplement.\arabic{algorithm}}
\renewcommand{\theHequation}{supplement.\arabic{equation}}
\titleformat{\section}
  {\normalfont\large\bfseries}
  {\thesection}
  {1em}
  {}
\captionsetup[figure]{name = Figure}
\captionsetup[table]{name = Table}
\floatname{algorithm}{Algorithm}
\captionsetup*[algorithm]{name = Algorithm}
\hypersetup{pageanchor=false}
\MakeManuscriptTitlePage
  {\pdfbookmark[0]{Supplementary Material}{supplementary-material}%
   Supplementary Material\par\vspace{0.35cm}{\large\ManuscriptTitle}}
  {\SupplementaryContents}
\pagenumbering{arabic}
\renewcommand{\thepage}{S\arabic{page}}
\hypersetup{pageanchor=true}
}
\makeatother

\newcommand{\expit}{\operatorname{expit}}
\newcommand{\logit}{\operatorname{logit}}
\newcommand{\ind}{\mathbb{I}}
\hypersetup{pdftitle={\ManuscriptTitle},pdfauthor={Divan Aristo Burger}}
\newcommand{\Prb}{\mathbb P}

\begin{document}
\hypersetup{pageanchor=false}
\MakeManuscriptTitlePage{\ManuscriptTitle}{\MainTitlePageContent}
\hypersetup{pageanchor=true}

\section{Introduction}
\label{sec:introduction}

Semicontinuous outcomes combine a point mass at zero with a continuous distribution of positive values. They arise when the absence of an outcome has a distinct interpretation from its amount, as in alcohol consumption and healthcare expenditure. In an alcohol treatment trial, a zero response indicates abstinence during the measurement window, whereas a positive response records consumption during that window. Treatment may affect these components differently. Longitudinal two-part models accommodate this distinction through separate regressions for occurrence and positive amount, with dependence between repeated responses~\cite{olsen2001,tooze2002}. Flexible positive distributions have also been studied in applications to repeated drinking measurements~\cite{liu2016}.

Missing follow-up measurements complicate estimation of both the probability of a zero response and the distribution of positive amounts. Participants with an unobserved response may have a different probability of abstinence, a different positive drinking amount, or both. Under the missing at random (MAR) assumption, recorded outcomes and covariates suffice to explain the observation process. Because the observed data cannot establish this assumption, sensitivity analysis should examine plausible alternatives. Shared parameter and copula models have been developed for semicontinuous longitudinal outcomes with nonrandom dropout and informative censoring~\cite{jaffa2022}. A complementary approach specifies distributions for selected missing responses directly, expressing departures from the primary assumption in terms that can be discussed clinically.

Reference-based multiple imputation (RBMI) constructs distributions for missing outcomes using features of a reference treatment group~\cite{carpenter2013,cro2020}. For example, a sensitivity assumption may remove some or all of an active treatment contrast after a specified event, while retaining information from the participant's observed outcomes. Reference assumptions have also been allowed to differ between costs and effectiveness in joint economic analyses~\cite{leurent2020}. For a single semicontinuous endpoint, treatment effects on the probability of a zero response and on positive amounts may diminish to different degrees. For example, in an alcohol treatment trial, the effect on abstinence may persist while the effect on consumption among those who drink weakens.

Gaussian copula RBMI frameworks have recently been developed for repeated counts using negative binomial margins and for bounded discrete outcomes using discrete Kumaraswamy margins~\cite{burgernb,burgerdk}. These formulations separate reference assumptions about the margins from the dependence structure used to condition on retained outcomes. For semicontinuous outcomes, borrowing must distinguish the probability mass at zero from the continuous distribution above zero, and a change in either component can affect the conditional imputation distribution. Treating the endpoint through a single location adjustment obscures this distinction. Bayesian augmentation for copulas with discrete and continuous margins provides a computational basis for handling its mixed support~\cite{smith2012}.

We develop RBMI with separate regressions for zero probabilities and positive amounts. For the model studied here, we use logistic zero probabilities and gamma positive distributions parameterized through their arithmetic means. A Gaussian copula connects repeated measurements, and two sensitivity weights separately attenuate the active treatment contrasts in the zero and positive amount predictors. The family includes continuation of the treatment effects, borrowing in either component alone, partial borrowing, and replacement by the reference distribution. All rules use one fitted posterior distribution given the observed data. Their interpretation is marginal: after conditioning on retained responses, changing the zero probability can also change positive imputations. We derive the conditional imputation distribution and establish how the borrowing weights order imputed outcomes under specified conditions. The motivating example is the EXALT alcohol use disorder trial, in which repeated alcohol amounts exhibit exact zeros, a skewed positive distribution, and substantial missing follow-up.

Inference after completion (imputation) requires separate consideration~\cite{bartlett2023}. Information anchoring has been established approximately for specified controlled imputation procedures with longitudinal continuous outcomes~\cite{cro2019}, but those results do not establish the same property for the present mixed distribution and analysis of the imputed datasets. We combine estimates using Rubin’s rules and assess bias and interval coverage in the simulation study.

The remainder of the paper is organized as follows. \autoref{sec:motivation} introduces the motivating dataset. \autoref{sec:methods} develops the model for the observed data, rules for reference borrowing, conditional imputation, and inference after imputation. \autoref{sec:simulation} presents the simulation study, and \autoref{sec:application} presents the application. \autoref{sec:discussion} discusses interpretation, limitations, and further work.

\section{Motivating dataset}
\label{sec:motivation}

EXALT was a randomized trial of exenatide administered once weekly versus placebo for alcohol use disorder, with 62 participants assigned to exenatide and 65 to placebo~\cite{exalt2022}. The public dataset includes total alcohol consumption, in grams, for the intended preceding 30 days at baseline and nominal weeks~4, 12, 20, and 26~\cite{exaltdata2022}. We consider this amount outcome, rather than the trial's primary endpoint of heavy drinking days. Zero consumption and the amount consumed when positive have distinct interpretations, making the data suitable for investigating separate sensitivity assumptions for the zero and positive components.

We organize the data by scheduled visits and screen assessment timing against the available metadata. Nineteen positive values are excluded from their nominal visit positions because their assignment appears incompatible with, or cannot be corroborated by, the assessment metadata. All 127 participants remain in the analysis. The visit assignments are inferred from the available metadata and cannot be verified against exact measurement dates. Supporting Information \autoref{supp:data} documents the screening rule and exclusions.

The resulting dataset contains 314 observed values among 508 scheduled positions, including 49 zeros, with baseline consumption recorded for every participant. \autoref{tab:motivation} summarizes the retained measurements. Missingness increases from 11.8\% at week~4 to 55.9\% at week~26, while zeros account for 13.1\%--17.9\% of observed follow-up values. The positive amounts are right-skewed. Fourteen participants have no retained follow-up, and all but one of the 194 missing positions belong to final missing sequences.

\begin{table}[ht]
\caption{Descriptive summaries of alcohol consumption in the EXALT dataset organized by scheduled visits after screening assessment timing.}
\label{tab:motivation}
\centering
\begingroup
\small
\setlength{\tabcolsep}{4pt}
\begin{tabular}{@{}S[table-format=2.0]S[table-format=3.0]S[table-format=2.1]S[table-format=2.1]S[table-format=4.0]S[table-format=4.1]@{}}
\toprule
{\TableHeading{Week}} & {\TableHeading{Observed}} & {\TableHeading{Missing (\%)}} & {\TableHeading{Zero (\%)}} &
{\TableHeading{\shortstack{Positive\\median, g}}} &
{\TableHeading{\shortstack{Positive\\90th percentile, g}}}\\
\midrule
4  & 112 & 11.8 & 17.0 & 1026 & 2704.8\\
12 & 85  & 33.1 & 14.1 & 912  & 2995.2\\
20 & 61  & 52.0 & 13.1 & 804  & 2707.2\\
26 & 56  & 55.9 & 17.9 & 930  & 2202.0\\
\bottomrule
\end{tabular}
\par\smallskip
\begin{minipage}{\textwidth}
\footnotesize\justifying
There are 127 scheduled measurements at each visit. Missing percentages use this denominator; zero percentages use the observed count. Positive summaries exclude zeros. Values are pooled across treatment arms and describe retained measurements without adjustment for missingness.
\end{minipage}
\endgroup
\end{table}

Dates of treatment discontinuation and the actual numbers of recorded days are unavailable. The assessment metadata therefore cannot supply a verified trigger based on treatment discontinuation or establish a shorter observation window. \autoref{sec:application} states the operational trigger and estimand used for this illustration.

\FloatBarrier
\section{Methods}
\label{sec:methods}

\subsection{Data structure and scope of the sensitivity analysis}
\label{sec:datastructure}

Consider $n$ independent participants randomized to a reference arm, $A_i=0$, or an active arm, $A_i=1$, with fully observed baseline covariates $\bm X_i$. For participant $i=1,\ldots,n$, let $\bm Y_i=\left(Y_{i1},\ldots,Y_{iJ}\right)^\top$ contain semicontinuous outcomes at $J$ ordered visits, with $Y_{ij}\in\left[0,\infty\right)$. The outcome is assumed to be defined at each visit under the selected estimand. If an event such as death precludes its ordinary definition, a strategy for that event must be specified before applying the completion procedure.

Let $\mathcal O_i\subseteq\left\{1,\ldots,J\right\}$ contain the retained observed visits and $\mathcal M_i=\left\{1,\ldots,J\right\}\setminus\mathcal O_i$ the missing visits. Partition $\mathcal O_i$ into $\mathcal Z_i=\left\{j\in\mathcal O_i:y_{ij}=0\right\}$ and $\mathcal P_i=\left\{j\in\mathcal O_i:y_{ij}>0\right\}$, where lowercase $y_{ij}$ denotes a recorded value. Let $D_i\in\left\{1,\ldots,J+1\right\}$ be the trigger visit selected by the policy for the sensitivity analysis, with $D_i=J+1$ indicating no affected follow-up visit. This may be obtained from recorded event information or from a rule applied to the observation pattern. Write $\mathcal D_{\mathrm{obs}}=\left\{A_i,\bm X_i,D_i,\mathcal O_i,\bm y_{i,\mathcal O_i}:i=1,\ldots,n\right\}$ for the data used by the procedure. Every retained value is preserved under every sensitivity rule.

The model is fitted to the observed data under an ignorable MAR working assumption, with distinct parameters for the outcome and observation processes. Trigger information specifies the completion policy; its distribution is not modeled as an additional source of outcome information in this working likelihood. Sensitivity analysis then specifies alternative conditional distributions for selected missing responses without changing the likelihood of the observed data. These assumptions are indexed by prespecified sensitivity weights and are not estimated from the observed outcomes. They describe a completion law; their causal interpretation depends on the trial setting and chosen estimand.

\subsection{Semicontinuous marginal distributions}
\label{sec:margins}

The gamma family supplies the positive component throughout this paper, with regression on its arithmetic mean. The copula construction and conditional imputation can also use other continuous positive distributions through their cumulative distribution and quantile functions.

For component $c\in\left\{0,+\right\}$, define prespecified design vectors $\bm d_{cij}=\bm d_c\left(j,\bm X_i\right)\in\mathbb R^{p_c}$ and $\bm t_{cij}=\bm t_c\left(j,\bm X_i\right)\in\mathbb R^{q_c}$. The first describes the predictor for the reference arm, and the second specifies treatment contrasts. These vectors may contain visit indicators, baseline covariates, and their interactions, but do not themselves contain $A_i$. With corresponding coefficient vectors $\bm\alpha_c\in\mathbb R^{p_c}$ and $\bm\beta_c\in\mathbb R^{q_c}$, set
\begin{equation}
\eta_{cij}=\bm d_{cij}^{\top}\bm\alpha_c+
A_i\bm t_{cij}^{\top}\bm\beta_c,\qquad c\in\left\{0,+\right\}.
\label{eq:predictors}
\end{equation}
All marginal probabilities and expectations below condition on $A_i$ and $\bm X_i$, before conditioning on other follow-up outcomes. The zero probability and positive arithmetic mean are
\begin{equation}
\begin{aligned}
\pi_{ij}&=\expit\left(\eta_{0ij}\right),\qquad
m^+_{ij}=s_Y\exp\left(\eta_{+ij}\right),\\
\left.Y_{ij}\middle|Y_{ij}>0,A_i,\bm X_i\right.
&\sim\operatorname{Gamma}\left(k_j,\operatorname{scale}=m^+_{ij}/k_j\right),
\end{aligned}
\label{eq:regression}
\end{equation}
where $\expit\left(x\right)=\left\{1+\exp\left(-x\right)\right\}^{-1}$, $s_Y>0$ is a fixed measurement scale, and $k_j>0$ is the shape at visit $j$, shared across treatment arms and covariate values. Separate shapes allow the positive dispersion to vary by visit. Thus, $\exp\left(\bm t_{0ij}^{\top}\bm\beta_0\right)$ is the odds ratio for a zero response comparing the active arm with the reference arm, and $\exp\left(\bm t_{+ij}^{\top}\bm\beta_+\right)$ is the ratio of positive arithmetic means at the same visit and covariate values. The latter compares distributions conditional on positivity, rather than a causal effect within a fixed subgroup.

Let $G_k$ denote the gamma cumulative distribution function (CDF) with shape $k>0$ and unit scale, and define
\begin{equation}
g\left(y;m,k\right)=
\frac{\left(k/m\right)^k}{\Gamma\left(k\right)}y^{k-1}\exp\left(-ky/m\right),\qquad y>0,
\label{eq:gammadensity}
\end{equation}
where $\Gamma$ is the gamma function and $m>0$. The mixed CDF is zero for $y<0$ and, for $y\geq0$,
\begin{equation}
F_{ij}\left(y\right)=\pi_{ij}+
\left(1-\pi_{ij}\right)G_{k_j}\left(k_jy/m^+_{ij}\right),\qquad
\E\left(Y_{ij}\middle|A_i,\bm X_i\right)=\left(1-\pi_{ij}\right)m^+_{ij}.
\label{eq:margin}
\end{equation}
The positive coefficient of variation at visit $j$ is $k_j^{-1/2}$, with conditional variance $\left(m^+_{ij}\right)^2/k_j$. For $0<u<1$, the generalized inverse of $F_{ij}$ is
\begin{equation}
Q_{ij}\left(u\right)=
\begin{cases}
0,&0<u\leq\pi_{ij},\\[2pt]
\displaystyle\frac{m^+_{ij}}{k_j}
G_{k_j}^{-1}\left(\frac{u-\pi_{ij}}{1-\pi_{ij}}\right),&
\pi_{ij}<u<1.
\end{cases}
\label{eq:quantile}
\end{equation}

\subsection{Gaussian copula and mixed likelihood}
\label{sec:copula}

Let $\Phi$ and $\phi$ denote the standard normal CDF and density. Dependence between outcomes from the same participant is specified by
\begin{equation}
\bm Z_i\sim\Normal_J\left(\bm0,\bm R\left(\bm\psi\right)\right),\qquad
Y_{ij}=Q_{ij}\left\{\Phi\left(Z_{ij}\right)\right\},
\label{eq:copula}
\end{equation}
where $\Normal_d\left(\bm a,\bm B\right)$ denotes a $d$-variate normal distribution with mean $\bm a$ and covariance $\bm B$. The matrix $\bm R\left(\bm\psi\right)$ is positive definite with unit diagonal, and $\bm\psi$ contains its dependence parameters. We share this matrix across arms and participants. The latent Gaussian construction specifies the dependence model despite the atom at zero; uniqueness of a copula representation is not asserted for mixed margins.

For the application and simulation study, we use an AR(1) correlation model over scheduled visit indices:
\begin{equation}
R_{jj}=1,\qquad R_{j\ell}=\rho^{\left|j-\ell\right|}\ \text{for }j\ne\ell,\qquad -1<\rho<1.
\label{eq:correlation}
\end{equation}
Here, $\rho$ is the latent correlation between adjacent scheduled visits. The matrix is positive definite throughout the stated range, with independence at $\rho=0$ and alternating correlation signs across successive lags when $\rho<0$. Dependence is indexed by visit order rather than elapsed time, including when scheduled visits are unequally spaced. Missing visits retain their positions in this full matrix before observed and missing submatrices are selected. Other positive-definite parameterizations can be used within the same completion construction.

Write $\bm k=\left(k_1,\ldots,k_J\right)^\top$ and collect the outcome parameters as $\bm\theta=\left(\bm\alpha_0^\top,\bm\beta_0^\top,\bm\alpha_+^\top,\bm\beta_+^\top,\bm k^\top,\bm\psi^\top\right)^\top$. A positive observation determines $u_{ij}=F_{ij}\left(y_{ij}\right)$ and $z_{ij}=\Phi^{-1}\left(u_{ij}\right)$. An observed zero instead restricts its latent score to $z_{ij}\leq\Phi^{-1}\left(\pi_{ij}\right)$. Following copula data augmentation~\cite{smith2012}, introduce one auxiliary coordinate $v_{ij}\in\left(0,1\right)$ for each observed zero and set $u_{ij}=\pi_{ij}v_{ij}$. Let $\bm v_i=\left(v_{ij}:j\in\mathcal Z_i\right)$ and let $c_{\bm S}$ denote the Gaussian copula density with correlation matrix $\bm S$ (see \autoref{app:likelihood}). Let $\bm u_{i,\mathcal O_i}=\left(u_{ij}:j\in\mathcal O_i\right)^\top$ collect these coordinates in increasing visit order. The augmented contribution is
\begin{equation}
L_i^{\mathrm{aug}}\left(\bm\theta,\bm v_i\right)=
c_{\bm R_{\mathcal O_i\mathcal O_i}}
\left(\bm u_{i,\mathcal O_i}\right)
\prod_{j\in\mathcal Z_i}\pi_{ij}
\prod_{j\in\mathcal P_i}\left\{\left(1-\pi_{ij}\right)
g\left(y_{ij};m^+_{ij},k_j\right)\right\},
\label{eq:augmented}
\end{equation}
where $\bm R_{\mathcal A\mathcal B}$ selects rows $\mathcal A$ and columns $\mathcal B$ of $\bm R\left(\bm\psi\right)$. Integration over $\bm v_i$ recovers the observed mixed mass/density, as shown in \autoref{app:likelihood}. Missing coordinates are marginalized through the observed correlation submatrix. A participant with $\mathcal O_i=\varnothing$ contributes one to the conditional likelihood of the observed outcomes. Identification from the observed data requires sufficient variation in the regression predictors, positive observations to inform each gamma shape, and jointly observed visits at lags that distinguish the dependence parameters.

For a prior density $p\left(\bm\theta\right)$, the joint posterior is
\begin{equation}
p\left(\bm\theta,\bm v\middle|\mathcal D_{\mathrm{obs}}\right)
\propto p\left(\bm\theta\right)\prod_{i=1}^n
L_i^{\mathrm{aug}}\left(\bm\theta,\bm v_i\right),
\label{eq:posterior}
\end{equation}
where $\bm v$ collects all auxiliary coordinates for observed zeros. The coordinates $v_{ij}$ are not independently uniform under this posterior: their conditional distribution incorporates longitudinal dependence.

\subsection{Prior specification and posterior computation}
\label{sec:computation}

We use proper normal priors for the regression coefficients and the transformed gamma shape at each visit. Specifically, for $\bm\vartheta_c=\left(\bm\alpha_c^\top,\bm\beta_c^\top\right)^\top$, take independent priors
\begin{equation}
\begin{aligned}
\bm\vartheta_c&\sim\Normal_{p_c+q_c}\left(\bm0,\bm\Sigma_c\right),
\qquad c\in\left\{0,+\right\},\\
\lambda_j&=\log\sqrt{\log\left(1+1/k_j\right)}
\sim\Normal_1\left(\mu_\lambda,\sigma_\lambda^2\right),\qquad j=1,\ldots,J.
\end{aligned}
\label{eq:priors}
\end{equation}
The shape priors are independent across visits and independent of the coefficient blocks; their common fixed hyperparameters do not introduce hierarchical pooling. The covariance matrices $\bm\Sigma_c$ are fixed and positive definite, $\mu_\lambda\in\mathbb R$, and $\sigma_\lambda>0$. A proper prior for $\bm\psi$, independent of the preceding quantities, is supported on values yielding a valid correlation matrix. For \eqref{eq:correlation}, define $q_\rho=\left(\rho+1\right)/2$ and assign $q_\rho\sim\operatorname{Beta}\left(a_\rho,b_\rho\right)$ with fixed $a_\rho,b_\rho>0$. This induces a scaled beta prior on $\rho\in\left(-1,1\right)$. In the application and simulation study, we set $\bm\Sigma_c=25\bm I_{p_c+q_c}$, $\mu_\lambda=0$, $\sigma_\lambda=5$, and $a_\rho=b_\rho=1$, where $\bm I_d$ denotes the $d$-dimensional identity matrix. Thus, every regression coefficient and transformed shape has an independent $\Normal_1\left(0,5^2\right)$ prior, and the correlation has a uniform prior on $\left(-1,1\right)$.

A Metropolis-within-Gibbs sampler targets \eqref{eq:posterior}. Regression and transformed shape parameters are updated in blocks while holding the auxiliary coordinates for zeros on the unit interval fixed. Dependence parameters are updated on an unconstrained scale with the corresponding Jacobian. Latent scores for observed zeros are then updated from truncated normal full conditionals and transformed back to the auxiliary coordinates. The transformations and full conditionals are given in \autoref{app:likelihood}. The computational routines are written in C++ and called from R through \texttt{Rcpp} and \texttt{RcppArmadillo}~\cite{rcpp2011,rcpparmadillo2014}.

Convergence and precision are assessed across multiple chains using rank-normalized split $\widehat R$ and bulk and tail effective sample sizes~\cite{vehtari2021}. All draws after warmup are retained. Diagnostics are applied both to model parameters and to the summaries from the imputed datasets used for inference. Supporting Information \autoref{supp:computation} specifies the implementation, stopping criteria, and numerical checks. Posterior predictive assessment compares replicated zero frequencies, summaries of positive amounts, and longitudinal associations with their observed counterparts.

\subsection{Trigger and reference borrowing}
\label{sec:borrowing}

For the trigger defined in \autoref{sec:datastructure}, the borrowing indicator is $\delta_{ij}=\ind\left\{j\in\mathcal M_i,\ j\geq D_i\right\}$, where $\ind\left\{\cdot\right\}$ is the indicator function. A trigger based on a recorded intercurrent event may be used when its relation to the estimand is specified. When only the observation pattern is available, an operational alternative is
\begin{equation}
D_i=1+\max\left(\left\{0\right\}\cup\mathcal O_i\right).
\label{eq:tailtrigger}
\end{equation}
This rule identifies the first visit of the final missing sequence. It assigns $D_i=1$ to participants with no observed follow-up and $D_i=J+1$ when the final visit is observed. Intermittent gaps preceding that sequence use continuation of the treatment effects. This rule is based on the observation pattern and does not identify treatment discontinuation.

For fixed sensitivity weights $\bm\omega=\left(\omega_0,\omega_+\right)\in\left[0,1\right]^2$, define
\begin{equation}
\eta_{cij}^{\left(\bm\omega\right)}
=\bm d_{cij}^{\top}\bm\alpha_c+
\left(1-\omega_c\delta_{ij}\right)A_i\bm t_{cij}^{\top}\bm\beta_c,
\qquad c\in\left\{0,+\right\}.
\label{eq:borrowing}
\end{equation}
Substitution into \eqref{eq:regression}--\eqref{eq:quantile} defines $\pi_{ij}^{\left(\bm\omega\right)}$, $m_{ij}^{+,\left(\bm\omega\right)}$, $F_{ij}^{\left(\bm\omega\right)}$, and $Q_{ij}^{\left(\bm\omega\right)}$. The shapes at each visit and the dependence parameters are unchanged. Each weight removes a specified fraction of the contrast between the active and reference arms on its regression scale, so intermediate rules interpolate geometrically between zero odds and between positive means, respectively.

The rule $\left(0,0\right)$ retains the treatment effects. The rules $\left(1,0\right)$ and $\left(0,1\right)$ replace only the affected components for zeros and positive amounts, respectively. Under $\left(1,1\right)$, the entire affected margin equals the reference margin at the same visit and covariate values. We call this full reference borrowing, or copula jump to reference (J2R). This definition concerns marginal replacement under a common latent correlation; it does not assert equivalence to every Gaussian J2R covariance construction. Margins in the reference arm and all margins for retained observations are unchanged for every rule.

\subsection{Conditional completion and its interpretation}
\label{sec:completion}

At a retained joint posterior draw, reconstruct $\bm z_{i,\mathcal O_i}$ using the matching parameters and auxiliary coordinates for observed zeros. For a participant with both observed and missing visits, generate the missing latent vector jointly from
\begin{equation}
\left.\bm Z_{i,\mathcal M_i}\middle|
\bm Z_{i,\mathcal O_i}=\bm z_{i,\mathcal O_i},\bm\theta\right.
\sim\Normal_{\left|\mathcal M_i\right|}\left(\bm h_i,\bm V_i\right),
\label{eq:conditionalnormal}
\end{equation}
where
\begin{equation}
\begin{aligned}
\bm h_i&=\bm R_{\mathcal M_i\mathcal O_i}
\bm R_{\mathcal O_i\mathcal O_i}^{-1}\bm z_{i,\mathcal O_i},\\
\bm V_i&=\bm R_{\mathcal M_i\mathcal M_i}-
\bm R_{\mathcal M_i\mathcal O_i}
\bm R_{\mathcal O_i\mathcal O_i}^{-1}
\bm R_{\mathcal O_i\mathcal M_i}.
\end{aligned}
\label{eq:conditionalmoments}
\end{equation}
When $\mathcal O_i=\varnothing$, use $\bm h_i=\bm0$ and $\bm V_i=\bm R$; when $\mathcal M_i=\varnothing$, no draw is required. For a finite prespecified set $\Omega\subset\left[0,1\right]^2$ of sensitivity rules, one latent draw can be transformed under every rule using
\begin{equation}
Y_{ij}^{\left(r,\bm\omega\right)}=
\begin{cases}
y_{ij},&j\in\mathcal O_i,\\
Q_{ij}^{\left(\bm\omega\right)}
\left\{\Phi\left(Z_{ij}^{\left(r\right)}\right)\right\},&j\in\mathcal M_i,
\end{cases}
\qquad \bm\omega\in\Omega,
\label{eq:completion}
\end{equation}
where $M$ is the number of retained posterior draws and $r=1,\ldots,M$ indexes their completed datasets. All quantities on the right are evaluated at draw $r$. A single parameter draw is shared by all participants within that completion. Reusing latent draws across rules preserves each rule's distribution and makes comparisons less affected by independent simulation noise.

The resulting conditional distribution generally differs from the specified working margin. Conditional on $\bm\theta$ and the observed latent scores, let $h_{ij}$ and $s_{ij}^2>0$ denote the relevant entries of $\bm h_i$ and the diagonal of $\bm V_i$. Then,
\begin{equation}
\Prb\left(Y_{ij}^{\left(\bm\omega\right)}\leq y
\middle|\bm z_{i,\mathcal O_i},\bm\theta\right)
=
\Phi\left(
\frac{\Phi^{-1}\left\{F_{ij}^{\left(\bm\omega\right)}\left(y\right)\right\}-h_{ij}}{s_{ij}}
\right),\qquad y\geq0.
\label{eq:conditionalcdf}
\end{equation}
In particular, its value at zero is the conditional zero probability, which need not equal $\pi_{ij}^{\left(\bm\omega\right)}$. Conditioning only on recorded outcomes additionally integrates over uncertainty in their zero auxiliaries. The derivation and borrowing properties are given in \autoref{app:properties}.

Changing $\omega_+$ alone leaves the zero threshold unchanged at paired latent draws. Changing $\omega_0$ leaves the positive marginal gamma law unchanged, but also changes the probability passed to its inverse CDF in the positive branch of \eqref{eq:quantile}. Positive imputations conditional on history can therefore change under borrowing through the zero component. Full reference borrowing likewise retains information from the observed history in the active arm, which continues to be scored through its original margins.

At visit $j$, with $k_j$ and the latent probability held fixed, the mixture quantile is nonincreasing in the zero probability and nondecreasing in the positive mean. Consequently, if $\bm t_{0ij}^\top\bm\beta_0\geq0$ and $\bm t_{+ij}^\top\bm\beta_+\leq0$ at a given posterior draw, increasing either borrowing weight cannot decrease an affected imputation in the active arm under paired latent draws. These conditions apply at the given visit and covariate values. They do not establish monotonicity of a treatment contrast adjusted by regression or of averages over posterior draws with different signs.

\autoref{alg:imputation} summarizes posterior predictive completion and analysis.

\begin{algorithm}[ht]
\caption{Reference-based imputation with separate borrowing for the zero and positive components under a Gaussian copula.}
\label{alg:imputation}
\begin{minipage}{\linewidth}
\small
\textbf{Inputs.} Observed dataset $\mathcal D_{\mathrm{obs}}$; trigger policy and indicators $\delta_{ij}$; rule set $\Omega$; retained joint draws $\left\{\left(\bm\theta^{\left(r\right)},\bm v^{\left(r\right)}\right):r=1,\ldots,M\right\}$ from \eqref{eq:posterior}; and the analysis specified in \autoref{sec:analysis}.

\begin{enumerate}[label=\textbf{\arabic*.},leftmargin=1.8em,itemsep=4pt,topsep=5pt]
\item \textbf{Select a joint posterior draw.} For $r=1,\ldots,M$, use $\bm\theta^{\left(r\right)}$ for every participant and its matching auxiliary variables for observed zeros. Do not redraw parameters separately by participant or sensitivity rule.
\item \textbf{Recover the retained latent history.} For each participant and $j\in\mathcal O_i$, set
$u_{ij}^{\left(r\right)}=\pi_{ij}^{\left(r\right)}v_{ij}^{\left(r\right)}$ if $y_{ij}=0$, and
$u_{ij}^{\left(r\right)}=F_{ij}^{\left(r\right)}\left(y_{ij}\right)$ otherwise. Set
$z_{ij}^{\left(r\right)}=\Phi^{-1}\left(u_{ij}^{\left(r\right)}\right)$.
\item \textbf{Draw the missing latent coordinates jointly.} For each participant with $\mathcal M_i\ne\varnothing$, calculate \eqref{eq:conditionalmoments} and draw from \eqref{eq:conditionalnormal}. Use the unconditional latent law if no history is observed. Retain this latent draw for all rules.
\item \textbf{Apply each reference rule.} For every $\bm\omega\in\Omega$, calculate the modified predictors in \eqref{eq:borrowing}; transform the missing coordinates using \eqref{eq:completion} with the same shapes $k_j^{\left(r\right)}$ at each visit under every rule; and copy all retained observations unchanged.
\item \textbf{Analyze and retain.} Apply the prespecified analysis to each rule's imputed dataset. Store its estimate $\widehat\Delta_r^{\left(\bm\omega\right)}$ and variance $U_r^{\left(\bm\omega\right)}$. Retain these for every draw after warmup.
\end{enumerate}
\textbf{Outputs.} For each rule, the estimates and variances from the $M$ imputed datasets, the pooled estimate and Rubin interval, and diagnostics for posterior convergence and Monte Carlo precision.
\end{minipage}
\end{algorithm}

\subsection{Target of inference and analysis after imputation}
\label{sec:analysis}

The target is a standardized contrast in mean outcomes at the final visit, including zeros, under the selected completion law. To distinguish that target from the imputation parameters, let $\mathcal H=\left(D,\mathcal O,\bm Y_{\mathcal O}\right)$ denote a participant's trigger, retained history, and observation pattern, and let $P_{\mathrm{obs}}$ denote their population distribution together with treatment and baseline covariates. At fixed $\bm\theta$, write $K_{\bm\theta,\bm\omega}$ for the conditional completion kernel in \autoref{sec:completion}, after integrating uncertainty in the auxiliary variables for observed zeros. Combining $P_{\mathrm{obs}}$ with this kernel defines a completed law $P_{\bm\theta,\bm\omega}$. For a specified population value $\bm\theta_\star$ of the parameters of the working model, define
\begin{equation}
\Delta_{\bm\omega}
=\int\E_{P_{\bm\theta_\star,\bm\omega}}
\left(Y_J\middle|A=1,\bm X=\bm x\right)\,P_X\left(\mathrm{d}\bm x\right)
-\int\E_{P_{\bm\theta_\star,\bm\omega}}
\left(Y_J\middle|A=0,\bm X=\bm x\right)\,P_X\left(\mathrm{d}\bm x\right),
\label{eq:estimand}
\end{equation}
where $P_X$ is the baseline marginal of $P_{\mathrm{obs}}$, corresponding to the population sampled by the trial. The expectations average over retained histories and missingness patterns within each arm. The working model supplies $\bm\theta_\star$ when correctly specified; under misspecification, the fitted procedure may target a different functional that depends on the model. In particular, averaging only $\left(1-\pi_{ij}^{\left(\bm\omega\right)}\right)m_{ij}^{+,\left(\bm\omega\right)}$ generally does not give \eqref{eq:estimand}. The construction of the completed law is expanded in \autoref{app:inference}.

For estimation, choose $q$ fully observed baseline adjustment features $\bm b\left(\bm X_i\right)\in\mathbb R^q$, and center them over the analysis population:
\begin{equation}
\widetilde{\bm b}_i=
\bm b\left(\bm X_i\right)-\frac1n\sum_{\ell=1}^n\bm b\left(\bm X_\ell\right),
\qquad
\bm w_i=\left(1,A_i,\widetilde{\bm b}_i^\top,
A_i\widetilde{\bm b}_i^\top\right)^\top.
\label{eq:analysisdesign}
\end{equation}
Let $\bm W$ have rows $\bm w_i^\top$, with full column rank $p_{\mathrm a}=2+2q<n$. For each completed dataset, fit the working least squares regression
\begin{equation}
Y_{iJ}^{\left(r,\bm\omega\right)}
=\gamma_0+\gamma_A A_i+
\widetilde{\bm b}_i^\top\bm\gamma_b+
A_i\widetilde{\bm b}_i^\top\bm\gamma_{Ab}+e_i.
\label{eq:analysis}
\end{equation}
Here, $\gamma_0$ and $\gamma_A$ are scalar coefficients, $\bm\gamma_b,\bm\gamma_{Ab}\in\mathbb R^q$, and $e_i$ is a working residual. The centered design makes $\widehat\Delta_r^{\left(\bm\omega\right)}=\widehat\gamma_A$ exactly the fitted difference between arm means standardized over the pooled empirical baseline distribution. Fully interacted adjustment has a large-sample justification for randomized comparisons under suitable regularity conditions~\cite{lin2013,negi2021}. The regression is a working analysis of the mean and does not impose Gaussian or homoscedastic outcomes on the imputation model. For the population target in \eqref{eq:estimand}, the empirical baseline distribution estimates $P_X$, so its sampling variability also contributes to uncertainty. The variance $U_r^{\left(\bm\omega\right)}$ combines the heteroscedasticity-consistent HC3 variance of the treatment coefficient~\cite{mackinnon1985} with a contribution for empirical standardization~\cite{negi2021}. Its formula and complete-data justification are given in \autoref{app:inference}.

\subsection{Rubin pooling and numerical precision}
\label{sec:pooling}

For a fixed rule, suppress its superscript and combine the estimates and variances from the $M\geq2$ imputed datasets using Rubin's rules~\cite{rubin1987}:
\begin{equation}
\begin{aligned}
\overline\Delta&=\frac1M\sum_{r=1}^M\widehat\Delta_r,
&
\overline U&=\frac1M\sum_{r=1}^M U_r,\\
B&=\frac1{M-1}\sum_{r=1}^M
\left(\widehat\Delta_r-\overline\Delta\right)^2,
&
T&=\overline U+\left(1+\frac1M\right)B.
\end{aligned}
\label{eq:rubin}
\end{equation}
A nominal $100\left(1-\alpha\right)\%$ interval is
$\overline\Delta\pm t_{\nu,1-\alpha/2}\sqrt T$, where $\alpha\in\left(0,1\right)$ is the significance level, $t_{\nu,u}$ is the $u$-quantile of Student's $t$ distribution, and $\nu$ is the Barnard-Rubin adjusted degrees of freedom using $\nu_{\mathrm{com}}=n-p_{\mathrm a}$~\cite{barnard1999}. The formula and limiting cases appear in \autoref{app:inference}.

One completion is generated per retained posterior draw. Serial correlation means that $M$ is not an effective sample size, so Monte Carlo error is assessed separately for $\overline\Delta$ and $T$ using the multichain analysis series. Supporting Information \autoref{supp:precision} describes these checks. The usual finite-$M$ Rubin expression is retained; it is not claimed to correct arbitrary MCMC dependence.

Rubin pooling supplies the prespecified uncertainty summary, but is not a proof of congeniality, information anchoring, or frequentist calibration for this completion model and analysis pairing~\cite{meng1994,cro2019,bartlett2023}.

\FloatBarrier
\section{Simulation study}
\label{sec:simulation}

\subsection{Design}

The simulation assessed recovery of the 14 outcome parameters and estimation of the final mean contrast after imputation. Parameter recovery was assessed from the posterior fitted to the observed data, before imputation. Each scenario comprised \SimReplicates{} independently generated trials with balanced treatment allocation, three visits after baseline, and one covariate $X_i\sim\Normal_1\left(0,1\right)$. The generating predictors were
\begin{equation}
\begin{aligned}
\eta_{0ij}&=\logit\left(0.15\right)-0.25X_i+\log\left(1.5\right)A_i,\\
\eta_{+ij}&=\log\left(m_{0j}^{+}\right)+0.30X_i+\log\left(0.90\right)A_i,
\end{aligned}
\label{eq:simparameters}
\end{equation}
where $\left(m_{01}^{+},m_{02}^{+},m_{03}^{+}\right)=\left(1.4,1.2,1.1\right)$ are the positive means in the reference arm at $X_i=0$. We set $s_Y=1$, $k_j=1.3$, and $\rho=0.80$ in the AR(1) copula over visit indices. The design reflects the application's modest zero frequency, skewed positive amounts, and strong dependence, with three follow-up visits rather than four. The fitted model estimated a separate shape at each visit.

\autoref{tab:simulation} varies sample size and missingness. Dropout depended on treatment, baseline, and the previous observed amount; its intercepts were calibrated to the stated population targets. After dropout, outcomes followed each generating rule in $\Omega=\left\{0,1/2,1\right\}^2$, preserving the latent dependence with the observed history. The nine rules share the same observed dataset within a replicate, so one posterior fit supports all nine imputation rules. Parameter recovery is therefore identical across these generating rules. The priors were those in \autoref{sec:computation}, and all retained draws contributed to imputation.

\begin{table}[tbp]
\caption{Simulation scenarios with three visits after baseline.}
\label{tab:simulation}
\centering
\begingroup
\small
\setlength{\tabcolsep}{5pt}
\begin{tabular}{@{}llS[table-format=3.0]*{3}{S[table-format=2.0, table-column-width=2.65em]}@{}}
\toprule
 & & & \multicolumn{3}{c}{\TableHeading{Missing by visit (\%)}}\\
\cmidrule(l){4-6}
{\TableHeading{Scenario}} & {\TableHeading{Description}} & {\TableHeading{$n$}} & {\TableHeading{1}} & {\TableHeading{2}} & {\TableHeading{3}}\\
\midrule
C1 & Complete follow-up & 200 & 0 & 0 & 0\\
M1 & Main setting & 200 & 10 & 25 & 40\\
M2 & Larger sample & 300 & 10 & 25 & 40\\
M3 & More missingness & 200 & 15 & 35 & 55\\
\bottomrule
\end{tabular}
\par\smallskip
\begin{minipage}{\textwidth}
\footnotesize\justifying
Missingness entries are pooled population targets under monotone dropout, not fixed fractions imposed on each replicate. Treatment allocation is balanced. All other generating parameters are shared.
\end{minipage}
\endgroup
\end{table}

The analysis of each completed dataset regressed the final outcome, including zeros, on treatment, centered baseline, and their interaction, with HC3 variances augmented for empirical standardization and Rubin pooling as in \autoref{sec:analysis} and \autoref{sec:pooling}. Bias was calculated against the population contrast under the corresponding generating rule, averaging over covariates, outcomes, and dropout. These targets were computed independently of the fitted models. Applying the same regression and augmented variance to the complete outcomes before masking provided a benchmark. We report bias, its Monte Carlo standard error (MCSE), empirical standard deviation, and root mean squared error for matched generating and imputation assumptions. Supporting Information \autoref{supp:simulation} gives the generation, numerical controls, variance comparisons, and assessment of mismatched assumptions. Performance measures and their Monte Carlo uncertainty follow the principles in Morris et al.~\cite{morris2019}.

\subsection{Results}

There were \SimFlaggedFits{} diagnostic flags and \SimFailedFits{} numerical failures among the \SimTotalFits{} fits. \autoref{tab:simulationparameters} compares recovery of the original model parameters, with C1 providing a benchmark under complete follow-up. Posterior interval coverage was broadly near nominal for many parameters, ranging from \SimParameterCoverageMin\% to \SimParameterCoverageMax\% across scenarios. Some undercoverage remained under both complete and incomplete follow-up, including for the correlation in M1 and M3. The zero intercepts tended to be underestimated, while gamma shapes were overestimated and the correlation underestimated. Increasing the sample size generally improved precision. M3, which targeted 55\% missingness at the final visit with $n=200$, showed the largest absolute biases in the final zero intercept and gamma shape.

Bias in the final mean contrast under matched assumptions ranged from $\SimBiasMinMone$ to $\SimBiasMaxMone$ in M1, $\SimBiasMinMtwo$ to $\SimBiasMaxMtwo$ in M2, and $\SimBiasMinMthree$ to $\SimBiasMaxMthree$ in M3 (\autoref{tab:simulationimputation}). The biases were small relative to empirical variability, with a maximum absolute bias of $\SimMatchedBiasAbsoluteMax$ across all scenarios and rules. For example, continuation in M1 gave bias $\SimContinuationBiasMone$ (MCSE $\SimContinuationBiasMcseMone$) against a true contrast of $\SimTruthContinuation$. Stronger reference borrowing generally reduced empirical variability, while also changing the target contrast. Rubin intervals were conservative after imputation; detailed coverage and variance comparisons are reported in Supporting Information \autoref{supp:simulationuncertainty}.

\FloatBarrier
\begin{landscape}
\begin{table}[p]
\caption{Recovery of the 14 model parameters across 300 simulated datasets per scenario.}
\label{tab:simulationparameters}
\centering
\begingroup
\small
\setstretch{1}
\setlength{\tabcolsep}{3pt}
\renewcommand{\arraystretch}{1.12}
\begin{tabular}{@{}lS[table-format=-1.3]*{4}{S[table-format=-1.3]S[table-format=1.3]S[table-format=2.1]}@{}}
\toprule
 &  & \multicolumn{3}{c}{\TableHeading{C1}} & \multicolumn{3}{c}{\TableHeading{M1}} & \multicolumn{3}{c}{\TableHeading{M2}} & \multicolumn{3}{c}{\TableHeading{M3}} \\
 &  & \multicolumn{3}{c}{\TableHeading{$n=200$}} & \multicolumn{3}{c}{\TableHeading{$n=200$}} & \multicolumn{3}{c}{\TableHeading{$n=300$}} & \multicolumn{3}{c}{\TableHeading{$n=200$}} \\
 &  & \multicolumn{3}{c}{\TableHeading{Complete follow-up}} & \multicolumn{3}{c}{\TableHeading{40\% missing}} & \multicolumn{3}{c}{\TableHeading{40\% missing}} & \multicolumn{3}{c}{\TableHeading{55\% missing}} \\
\cmidrule(lr){3-5}\cmidrule(lr){6-8}\cmidrule(lr){9-11}\cmidrule(l){12-14}
{\TableHeading{Parameter}} & {\TableHeading{Truth}} & {\TableHeading{Bias}} & {\TableHeading{ESD}} & {\TableHeading{CP (\%)}} & {\TableHeading{Bias}} & {\TableHeading{ESD}} & {\TableHeading{CP (\%)}} & {\TableHeading{Bias}} & {\TableHeading{ESD}} & {\TableHeading{CP (\%)}} & {\TableHeading{Bias}} & {\TableHeading{ESD}} & {\TableHeading{CP (\%)}} \\
\midrule
\multicolumn{14}{@{}l}{\textit{Zero probability}}\\
Intercept 1 & -1.735 & -0.054 & 0.242 & 94.3 & -0.067 & 0.288 & 91.0 & -0.020 & 0.225 & 94.0 & -0.056 & 0.279 & 95.0 \\
Intercept 2 & -1.735 & -0.042 & 0.242 & 94.3 & -0.055 & 0.298 & 92.0 & -0.017 & 0.221 & 93.3 & -0.054 & 0.278 & 95.0 \\
Intercept 3 & -1.735 & -0.042 & 0.248 & 94.0 & -0.064 & 0.297 & 93.0 & -0.027 & 0.233 & 94.3 & -0.070 & 0.311 & 93.7 \\
Treatment & 0.405 & 0.004 & 0.268 & 95.3 & -0.004 & 0.315 & 94.3 & 0.000 & 0.238 & 96.0 & 0.009 & 0.323 & 95.3 \\
Baseline & -0.250 & -0.005 & 0.142 & 96.7 & -0.027 & 0.159 & 93.3 & -0.006 & 0.135 & 92.7 & -0.025 & 0.167 & 94.0 \\
\addlinespace[3pt]
\multicolumn{14}{@{}l}{\textit{Positive mean}}\\
Intercept 1 & 0.336 & -0.003 & 0.086 & 96.0 & -0.006 & 0.097 & 92.0 & -0.003 & 0.074 & 94.0 & -0.005 & 0.088 & 96.3 \\
Intercept 2 & 0.182 & -0.004 & 0.089 & 95.0 & -0.008 & 0.097 & 93.3 & 0.000 & 0.078 & 94.3 & -0.016 & 0.095 & 95.7 \\
Intercept 3 & 0.095 & -0.005 & 0.090 & 92.3 & -0.006 & 0.101 & 94.0 & -0.001 & 0.082 & 94.0 & -0.021 & 0.106 & 96.3 \\
Treatment & -0.105 & -0.006 & 0.102 & 94.7 & -0.001 & 0.111 & 94.7 & -0.007 & 0.095 & 93.0 & 0.000 & 0.124 & 93.3 \\
Baseline & 0.300 & 0.005 & 0.050 & 95.3 & 0.006 & 0.056 & 95.3 & -0.003 & 0.049 & 92.3 & -0.003 & 0.065 & 92.0 \\
\addlinespace[3pt]
\multicolumn{14}{@{}l}{\textit{Gamma shape}}\\
$k_1$ & 1.300 & 0.007 & 0.123 & 95.0 & 0.029 & 0.137 & 94.7 & 0.020 & 0.112 & 93.0 & 0.018 & 0.132 & 96.0 \\
$k_2$ & 1.300 & 0.022 & 0.124 & 91.3 & 0.033 & 0.141 & 93.3 & 0.026 & 0.110 & 94.7 & 0.031 & 0.151 & 95.0 \\
$k_3$ & 1.300 & 0.024 & 0.123 & 95.0 & 0.016 & 0.153 & 94.7 & 0.010 & 0.128 & 95.0 & 0.041 & 0.199 & 94.3 \\
\addlinespace[3pt]
\multicolumn{14}{@{}l}{\textit{Dependence}}\\
$\rho$ & 0.800 & -0.007 & 0.022 & 95.3 & -0.014 & 0.028 & 91.7 & -0.007 & 0.022 & 93.3 & -0.013 & 0.030 & 91.0 \\
\bottomrule
\end{tabular}
\par\smallskip
\begin{minipage}{\linewidth}
\footnotesize\justifying
Bias is the mean posterior estimate minus the generating value; ESD is the empirical standard deviation of those estimates; CP is coverage of the equal-tailed 95\% posterior interval. The regression coefficients retain their logit or log scales; $k_j$ and $\rho$ are shown on their model scales. Missingness percentages in the headings are population targets at the final visit. The Monte Carlo standard error of bias is ESD$/\sqrt{300}$. For coverage proportion $\widehat p$, it is $100\sqrt{\widehat p\left(1-\widehat p\right)/300}$ percentage points, approximately 1.3 at 95\% coverage.
\end{minipage}
\endgroup
\end{table}
\end{landscape}

\begin{table}[p]
\caption{Point estimation of the final mean contrast under matched generating and imputation assumptions, with 300 datasets per scenario.}
\label{tab:simulationimputation}
\centering
\begingroup
\small
\setstretch{1}
\setlength{\tabcolsep}{5pt}
\renewcommand{\arraystretch}{1.04}
\begin{tabular}{@{}S[table-format=1.1]S[table-format=1.1]S[table-format=-1.3]S[table-format=-1.3]@{\,(}S[table-format=1.3]@{)\hspace{9pt}}S[table-format=1.3]S[table-format=1.3]@{}}
\toprule
{\TableHeading{$\omega_0$}} & {\TableHeading{$\omega_+$}} & {\TableHeading{Truth}} & \multicolumn{2}{c}{\TableHeading{Bias (MCSE)}} & {\TableHeading{ESD}} & {\TableHeading{RMSE}} \\
\midrule
\multicolumn{7}{@{}l}{\TableHeading{C1: $n=200$; 0\% missing at the final visit}}\\
{All} & {All} & -0.157 & -0.003 & 0.009 & 0.154 & 0.154 \\
\addlinespace[5pt]
\multicolumn{7}{@{}l}{\TableHeading{M1: $n=200$; 40\% missing at the final visit}}\\
0.0 & 0.0 & -0.157 & -0.006 & 0.008 & 0.141 & 0.141 \\
0.5 & 0.0 & -0.144 & -0.006 & 0.008 & 0.136 & 0.135 \\
1.0 & 0.0 & -0.132 & -0.008 & 0.008 & 0.132 & 0.132 \\
0.0 & 0.5 & -0.136 & -0.007 & 0.007 & 0.124 & 0.124 \\
0.5 & 0.5 & -0.121 & -0.007 & 0.007 & 0.118 & 0.118 \\
1.0 & 0.5 & -0.108 & -0.008 & 0.007 & 0.113 & 0.114 \\
0.0 & 1.0 & -0.113 & -0.006 & 0.006 & 0.108 & 0.108 \\
0.5 & 1.0 & -0.097 & -0.005 & 0.006 & 0.101 & 0.101 \\
1.0 & 1.0 & -0.084 & -0.006 & 0.006 & 0.096 & 0.096 \\
\addlinespace[5pt]
\multicolumn{7}{@{}l}{\TableHeading{M2: $n=300$; 40\% missing at the final visit}}\\
0.0 & 0.0 & -0.157 & -0.009 & 0.007 & 0.122 & 0.123 \\
0.5 & 0.0 & -0.144 & -0.009 & 0.007 & 0.119 & 0.119 \\
1.0 & 0.0 & -0.132 & -0.009 & 0.007 & 0.116 & 0.116 \\
0.0 & 0.5 & -0.136 & -0.008 & 0.006 & 0.107 & 0.107 \\
0.5 & 0.5 & -0.121 & -0.007 & 0.006 & 0.102 & 0.102 \\
1.0 & 0.5 & -0.108 & -0.008 & 0.006 & 0.099 & 0.099 \\
0.0 & 1.0 & -0.113 & -0.005 & 0.005 & 0.092 & 0.092 \\
0.5 & 1.0 & -0.097 & -0.004 & 0.005 & 0.086 & 0.086 \\
1.0 & 1.0 & -0.084 & -0.005 & 0.005 & 0.082 & 0.082 \\
\addlinespace[5pt]
\multicolumn{7}{@{}l}{\TableHeading{M3: $n=200$; 55\% missing at the final visit}}\\
0.0 & 0.0 & -0.157 & -0.001 & 0.008 & 0.144 & 0.144 \\
0.5 & 0.0 & -0.139 & 0.000 & 0.008 & 0.137 & 0.137 \\
1.0 & 0.0 & -0.122 & -0.002 & 0.008 & 0.132 & 0.132 \\
0.0 & 0.5 & -0.129 & -0.003 & 0.007 & 0.118 & 0.118 \\
0.5 & 0.5 & -0.109 & -0.002 & 0.006 & 0.109 & 0.109 \\
1.0 & 0.5 & -0.092 & -0.004 & 0.006 & 0.103 & 0.103 \\
0.0 & 1.0 & -0.098 & -0.002 & 0.005 & 0.094 & 0.094 \\
0.5 & 1.0 & -0.078 & 0.000 & 0.005 & 0.083 & 0.083 \\
1.0 & 1.0 & -0.060 & -0.001 & 0.004 & 0.077 & 0.077 \\
\bottomrule
\end{tabular}
\par\smallskip
\begin{minipage}{\linewidth}
\footnotesize\justifying
The weights $\left(\omega_0,\omega_+\right)$ govern reference borrowing for the zero and positive components. $\left(0,0\right)$ retains the treatment effects, $\left(1,0\right)$ removes the contrast in zero probability, $\left(0,1\right)$ removes the contrast in positive means, and $\left(1,1\right)$ is jump to reference. All nine rules coincide in C1. Truth is the population mean contrast, averaging over baseline covariates, outcomes, and dropout. MCSE is the Monte Carlo standard error of bias; ESD is the empirical standard deviation of pooled estimates; RMSE is their root mean squared error relative to the population truth. Reference borrowing applies only after dropout. Missingness percentages are population targets. Coverage and variance comparisons are reported in Supporting Information \autoref{supp:simulationuncertainty}. All 1200 fits contribute; 0 were flagged and 0 failed.
\end{minipage}
\endgroup
\end{table}

\FloatBarrier

\section{Application to alcohol consumption}
\label{sec:application}

\subsection{Analysis specification}
\label{sec:applicationspecification}

The application specializes \autoref{sec:methods} to the four follow-up visits described in \autoref{sec:motivation}. Exenatide is the active arm. Each marginal predictor contains four visit intercepts, a common treatment coefficient, and a coefficient for baseline consumption after log transformation and standardization. The gamma shapes vary by visit and are shared across treatment arms, with independent priors and no hierarchical pooling. The positive mean is expressed in units of 1000 grams, and the correlation model uses scheduled visit indices, with a common signed latent correlation between adjacent visits.

The trigger is the beginning of the final missing sequence in \eqref{eq:tailtrigger}. The sensitivity grid is $\Omega=\left\{0,1/2,1\right\}^2$, so that the zero and positive components can borrow independently. The target contrast is mean consumption at week~26 in the exenatide arm minus that in the placebo arm, including zeros and standardized over the baseline distribution of the population represented by the trial. The pooled empirical baseline distribution estimates this population distribution. Analysis uses the baseline adjustment and variance accounting for empirical standardization in \autoref{sec:analysis}, followed by Rubin's rules.

The selected estimand uses a hypothetical strategy for survival: the endpoint is interpreted as consumption had participants remained alive, with otherwise unavailable outcomes following the specified completion law~\cite{pham2025}. The publication reports two deaths, one in each arm, but their participant identifiers and dates are unavailable in the released files. This strategy is an explicit extrapolation assumption; it does not treat consumption after death as an actually defined measurement.

\subsection{Model assessment and sensitivity results}
\label{sec:applicationresults}

The convergence and effective sample size criteria were satisfied across the four chains, with \num[group-digits=integer]{\ApplicationDrawsPerChain} draws retained from each chain. Posterior predictive checks reproduced the broad patterns of zero occurrence, positive amounts, and longitudinal association, although the model tended to predict higher positive 90th percentiles and higher overall means at later visits. Supporting Information \autoref{supp:application} gives the numerical diagnostics, posterior summaries, and predictive comparisons.

The posterior median abstinence odds ratio was $\ApplicationAbstinenceOddsRatioMedian$ (95\% credible interval $\ApplicationAbstinenceOddsRatioLower$ to $\ApplicationAbstinenceOddsRatioUpper$), and the corresponding ratio of positive means was $\ApplicationPositiveMeanRatioMedian$ ($\ApplicationPositiveMeanRatioLower$ to $\ApplicationPositiveMeanRatioUpper$). Both intervals included one. The adjacent latent correlation was $\ApplicationAdjacentCorrelationMedian$ ($\ApplicationAdjacentCorrelationLower$ to $\ApplicationAdjacentCorrelationUpper$), indicating substantial dependence between scheduled measurements on the latent scale.

\autoref{tab:rbmi} presents the adjusted mean contrasts at week~26. Retaining both treatment effects gave a difference of $\PrimaryContinuationEstimate$~g for exenatide relative to placebo. Replacing only the zero probability with that of the reference arm moved the estimate to $\PrimaryAbstinenceReferenceEstimate$~g; replacing only the positive distribution gave $\PrimaryPositiveReferenceEstimate$~g. Full reference borrowing gave $\PrimaryJumpToReferenceEstimate$~g. Thus, increasing either borrowing weight moved the estimated contrast toward zero in this dataset, and the intermediate rules showed the same pattern. All nine Rubin intervals were wide and included zero, leaving substantial uncertainty about the treatment contrast under every rule.

\begin{table}[htbp]
\caption{Sensitivity of the adjusted mean difference in alcohol consumption at week~26 to reference borrowing.}
\label{tab:rbmi}
\centering
\begingroup
\small
\setlength{\tabcolsep}{5pt}
\begin{tabular}{@{}S[table-format=1.1]S[table-format=1.1]S[table-format=-3.1]S[table-format=-3.1]S[table-format=3.1]@{}}
\toprule
 & & & \multicolumn{2}{c@{}}{\TableHeading{95\% Rubin interval}}\\
\cmidrule(l){4-5}
{\TableHeading{$\omega_0$}} & {\TableHeading{$\omega_+$}} & {\TableHeading{Difference, g}} & {\TableHeading{Lower}} & {\TableHeading{Upper}}\\
\midrule
0.0 & 0.0 & -158.1 & -767.0 & 450.8 \\
0.5 & 0.0 & -112.3 & -719.5 & 494.8 \\
1.0 & 0.0 & -77.7 & -687.0 & 531.5 \\
0.0 & 0.5 & -126.1 & -735.2 & 483.0 \\
0.5 & 0.5 & -77.6 & -688.6 & 533.3 \\
1.0 & 0.5 & -41.1 & -656.9 & 574.8 \\
0.0 & 1.0 & -89.1 & -721.2 & 543.1 \\
0.5 & 1.0 & -37.4 & -678.6 & 603.7 \\
1.0 & 1.0 & 1.4 & -650.0 & 652.9 \\
\bottomrule
\end{tabular}
\par\smallskip
\begin{minipage}{\textwidth}
\footnotesize\justifying
Differences compare exenatide with placebo and include zero amounts; negative values indicate lower consumption with exenatide. Amounts refer to the intended preceding 30 days. The weights $\left(\omega_0,\omega_+\right)$ remove the indicated fractions of the treatment coefficients for abstinence and positive amount at eligible missing visits. The rule $\left(0,0\right)$ retains both treatment effects and $\left(1,1\right)$ replaces both marginal components by their reference counterparts. Each rule uses \num[group-digits=integer]{\CompletionsPerRule} completions, with baseline adjustment, HC3 variances augmented for empirical standardization, and Rubin pooling as in \autoref{sec:analysis} and \autoref{sec:pooling}.
\end{minipage}
\endgroup
\end{table}

\FloatBarrier

\section{Discussion}
\label{sec:discussion}

The proposed framework extends copula RBMI to semicontinuous outcomes by allowing separate reference assumptions for zero occurrence and positive amounts. It builds on established two-part models, copula augmentation, and related count formulations~\cite{olsen2001,smith2012,burgernb,burgerdk}. Borrowing weights act on the marginal predictors, while retained observations inform conditional imputation. Consequently, changing the zero probability also changes the mapping to positive amounts, and full reference borrowing replaces the affected margins while preserving information from the observed history.

In simulations with correctly specified margins and dependence, matched generating and imputation assumptions gave small bias in the final mean contrast. Rubin intervals were conservative, particularly under full reference borrowing, whereas the same final visit analysis applied to complete outcomes had coverage from \SimCompleteCoverageMin\% to \SimCompleteCoverageMax\%. This comparison suggests that conservatism arises from the combined imputation and analysis procedure. The imputation model and working regression are not derived from a common joint model, and neither congeniality nor information anchoring has been established for this procedure~\cite{meng1994,cro2019,bartlett2023}. Bootstrapping incomplete participant records before refitting, imputation, and analysis is an alternative under appropriate conditions, at substantial computational cost~\cite{bartletthughes2020}.

In EXALT, increasing borrowing in either component attenuated the estimated reduction in alcohol consumption, with full borrowing giving a contrast close to zero. The separate weights distinguish sensitivity to assumptions about abstinence from sensitivity to assumptions about amounts among those who drink. All Rubin intervals included zero, so substantial uncertainty remained under every rule.

The EXALT trigger is based on the final missing sequence and does not identify treatment discontinuation. Interpretation also depends on the inferred assessment timing and hypothetical survival strategy documented in \autoref{sec:applicationspecification} and Supporting Information \autoref{supp:data}.

The gamma margins and shared Gaussian dependence provide a parsimonious implementation, but restrict the positive tails and couple occurrence and amount through one latent coordinate per outcome. The model therefore does not allow independently specified longitudinal dependence for these two features. Extensions could consider more flexible positive distributions or separate dependence structures for occurrence and amount. Predictive checks can guide these choices, although agreement with observed outcomes cannot validate the extrapolation to missing outcomes.

\appendix
\titleformat{\section}{\normalfont\large\bfseries}{Appendix \thesection}{1em}{}
\section{Mixed likelihood and posterior updates}
\label{app:likelihood}

For a $d\times d$ positive-definite correlation matrix $\bm S$, the Gaussian copula density is
\begin{equation}
c_{\bm S}\left(\bm u\right)=\left|\bm S\right|^{-1/2}
\exp\left\{-\frac12\bm z^\top
\left(\bm S^{-1}-\bm I_d\right)\bm z\right\},
\qquad z_j=\Phi^{-1}\left(u_j\right),
\label{eq:copuladensity}
\end{equation}
where $\left|\bm S\right|$ denotes the determinant and $\bm I_d$ is the identity matrix. For $d=1$, this density is one; for an empty observed set, the likelihood contribution is also defined as one.

The observed contribution is recovered by integrating the latent probability over the zero intervals. At an observed positive value, the change of variables is
\begin{equation*}
\mathrm{d}u_{ij}=\left(1-\pi_{ij}\right)g\left(y_{ij};m^+_{ij},k_j\right)\,\mathrm{d}y_{ij}.
\end{equation*}
At an observed zero, set $u_{ij}=\pi_{ij}v_{ij}$, giving
$\mathrm{d}u_{ij}=\pi_{ij}\,\mathrm{d}v_{ij}$ with $0<v_{ij}<1$. Therefore,
\begin{equation}
L_i\left(\bm\theta\right)
=\int_{\left(0,1\right)^{\left|\mathcal Z_i\right|}}
c_{\bm R_{\mathcal O_i\mathcal O_i}}
\left(\bm u_{i,\mathcal O_i}\right)
\prod_{j\in\mathcal Z_i}\pi_{ij}
\prod_{j\in\mathcal P_i}\left\{\left(1-\pi_{ij}\right)
g\left(y_{ij};m^+_{ij},k_j\right)\right\}\,\mathrm{d}\bm v_i,
\label{eq:observedlikelihood}
\end{equation}
which is the integral of \eqref{eq:augmented}. The intervals corresponding to observed zeros are integrated, not evaluated at their endpoints. Marginalizing the unobserved coordinates of a multivariate normal leaves the observed correlation submatrix, explaining why missing latent values need not be sampled during posterior fitting.

A Gibbs update for an observed zero can be written on the normal scale. For $j\in\mathcal Z_i$, let $\mathcal C_i=\mathcal O_i\setminus\left\{j\right\}$. Conditional on the other retained latent coordinates and the parameters, its untruncated normal mean and variance are
\begin{equation}
\begin{aligned}
a_{ij}&=\bm R_{j\mathcal C_i}\bm R_{\mathcal C_i\mathcal C_i}^{-1}
\bm z_{i,\mathcal C_i},\\
b_{ij}^2&=1-\bm R_{j\mathcal C_i}
\bm R_{\mathcal C_i\mathcal C_i}^{-1}\bm R_{\mathcal C_i j}.
\end{aligned}
\label{eq:zeromoments}
\end{equation}
Use $a_{ij}=0$ and $b_{ij}^2=1$ if $\mathcal C_i=\varnothing$. Draw from $\Normal_1\left(a_{ij},b_{ij}^2\right)$ truncated above at $\Phi^{-1}\left(\pi_{ij}\right)$, then set $v_{ij}=\Phi\left(z_{ij}\right)/\pi_{ij}$. The zero event is thus respected exactly, while dependence on the other retained outcomes is preserved.

Parameter updates instead hold $\bm v$ fixed. Recalculating $u_{ij}=\pi_{ij}v_{ij}$ after a proposed coefficient change maintains the fixed auxiliary domain and the factors $\pi_{ij}$ in \eqref{eq:augmented}. This is a different conditional update from holding zero scores fixed; their likelihood expressions must not be interchanged.

For each visit, the sampled shape coordinate in \eqref{eq:priors} satisfies
\begin{equation}
k_j=\left[\exp\left\{\exp\left(2\lambda_j\right)\right\}-1\right]^{-1}.
\label{eq:shapetransform}
\end{equation}
The normal prior is specified directly on each $\lambda_j$, so no Jacobian for a prior on $k_j$ is added when evaluating the posterior in these coordinates. For the AR(1) model indexed by visit order, sample $\zeta=\logit\left(q_\rho\right)=\log\left\{\left(1+\rho\right)/\left(1-\rho\right)\right\}$, so that $\rho=2\expit\left(\zeta\right)-1$. The scaled beta density on $\rho$ is the beta density at $q_\rho$ divided by two. Its factor $1/2$ cancels the factor two in $\mathrm{d}\rho/\mathrm{d}\zeta=2q_\rho\left(1-q_\rho\right)$, giving the transformed log prior density
\begin{equation}
a_\rho\log q_\rho+b_\rho\log\left(1-q_\rho\right)-\log\mathrm B\left(a_\rho,b_\rho\right).
\label{eq:correlationprior}
\end{equation}
Here, $\mathrm B$ is the beta function. At $a_\rho=b_\rho=1$, the density on $\rho$ is $1/2$ throughout $\left(-1,1\right)$; the prior on $\zeta$ remains nonuniform because of the Jacobian. Positive definiteness of \eqref{eq:correlation} follows from the construction $Z_{i1}=\varepsilon_{i1}$ and $Z_{ij}=\rho Z_{i,j-1}+\sqrt{1-\rho^2}\,\varepsilon_{ij}$ for $j=2,\ldots,J$, where the $\varepsilon_{ij}$ are independent standard normal variables. Its innovation variances are strictly positive for every $\left|\rho\right|<1$. Other dependence parameterizations require their own transformation Jacobian.

For the AR(1) model indexed by visit order, let $\bm\lambda=\left(\lambda_1,\ldots,\lambda_J\right)^\top$ and write the unconstrained parameter vector as $\bm\xi=\left(\bm\vartheta_0^\top,\bm\vartheta_+^\top,\bm\lambda^\top,\zeta\right)^\top$. Denote its augmented log posterior, up to a constant, by $\ell\left(\bm\xi,\bm v\right)$. It contains the log-likelihood in \eqref{eq:augmented}, the normal prior densities in \eqref{eq:priors}, and the transformed beta contribution in \eqref{eq:correlationprior}. At fixed $\bm v$, update three blocks in order: $\bm\vartheta_0$, $\left(\bm\vartheta_+^\top,\bm\lambda^\top\right)^\top$, and $\zeta$. This groups positive means and shapes, whose likelihood contributions are coupled.

For block $b\in\left\{1,2,3\right\}$, let $\mathcal B_b$ index its $d_b$ coordinates. A Gaussian random-walk proposal takes the form
\begin{equation}
\bm\xi_{\mathcal B_b}^{\star}
=\bm\xi_{\mathcal B_b}+s_b\bm L_b\bm\epsilon,
\qquad \bm\epsilon\sim\Normal_{d_b}\left(\bm0,\bm I_{d_b}\right),
\qquad \bm L_b\bm L_b^\top=\bm C_b,
\label{eq:blockproposal}
\end{equation}
where $s_b>0$ is a proposal scale and $\bm C_b$ is positive definite; the other coordinates remain fixed. Recompute the proposed marginal probabilities, positive scores, and, for the dependence block, correlation geometry. With $\bm v$ unchanged, accept the proposed full vector with probability
\begin{equation}
\min\left[1,\exp\left\{\ell\left(\bm\xi^\star,\bm v\right)
-\ell\left(\bm\xi,\bm v\right)\right\}\right].
\label{eq:blockacceptance}
\end{equation}
The proposal is symmetric, so its density cancels from this ratio. After the three moves, perform two systematic sweeps of the Gibbs updates for latent coordinates corresponding to zeros in \eqref{eq:zeromoments}, using each newly updated score in subsequent conditionals. Store the resulting parameter vector together with its matching zero auxiliaries. Proposal tuning is restricted to the initial adaptive phase; Supporting Information \autoref{supp:computation} gives the adaptation and continuation settings.

\section{Reference borrowing and conditional distribution properties}
\label{app:properties}

\subsection{Preservation of observed data and the reference limit}

For a fixed participant and observation pattern, construct a working joint distribution with the original margins at $\mathcal O_i$, modified margins at $\mathcal M_i$, and the common latent matrix $\bm R$. Integrating its missing coordinates gives \eqref{eq:observedlikelihood}, because a multivariate normal marginal depends only on $\bm R_{\mathcal O_i\mathcal O_i}$ and the retained transformations. Thus, all sensitivity rules have the same observed likelihood and use the same posterior. This construction defines a family of completion laws indexed by observation pattern; it does not identify the sensitivity weights from the data or supply a unique missingness mechanism.

At an affected visit in the active arm, $\omega_c=1$ removes the treatment term in component $c$ of \eqref{eq:borrowing}. Both terms disappear at $\bm\omega=\left(1,1\right)$, giving the reference zero probability and positive mean. Because $k_j$ is shared across treatment arms at visit $j$, the whole margin is then the reference margin. The conditional law still uses the original transformations of the retained observations in the active arm. In general, those transformations differ from transforming the same raw history through reference margins. Equality of the affected margins therefore does not establish equality of the conditional distributions given the same raw history.

\subsection{Conditional distribution and ordering}

For $y\geq0$, monotonicity of the generalized inverse yields
\begin{equation}
\left\{Q_{ij}^{\left(\bm\omega\right)}\left\{\Phi\left(Z_{ij}\right)\right\}\leq y\right\}
=
\left\{Z_{ij}\leq\Phi^{-1}\left\{F_{ij}^{\left(\bm\omega\right)}\left(y\right)\right\}\right\}
\label{eq:cdfevent}
\end{equation}
up to events of probability zero. Applying the univariate normal conditional distribution from \eqref{eq:conditionalnormal} gives \eqref{eq:conditionalcdf}, including the atom at zero. Its values for $y<0$ are zero. Integrating this conditional probability with respect to the posterior distribution of the auxiliary variables for observed zeros gives the law conditional on recorded history at fixed parameters; further integration over parameters gives the posterior predictive law.

For the positive branch of \eqref{eq:quantile}, the transformed probability $\left(u-\pi\right)/\left(1-\pi\right)$ for $u>\pi$ has derivative
\begin{equation}
\frac{\partial}{\partial\pi}\left(\frac{u-\pi}{1-\pi}\right)
=\frac{u-1}{\left(1-\pi\right)^2}<0.
\label{eq:quantilederivative}
\end{equation}
The gamma inverse CDF is increasing, so the mixture quantile is nonincreasing in $\pi$, including a possible transition to zero. At a fixed visit, for fixed $\pi$ and $k_j$, the positive branch is proportional to $m^+$. This proves the stated ordering in the two marginal parameters.

At an affected visit in the active arm, the derivatives of the two predictors with respect to their borrowing weights are
$-\bm t_{0ij}^\top\bm\beta_0$ and $-\bm t_{+ij}^\top\bm\beta_+$.
Under the sign conditions in \autoref{sec:completion}, borrowing reduces the zero probability and increases the positive mean. Both changes weakly increase the imputed amount at any fixed latent probability. This is an ordering of paired imputations at a fixed posterior draw. It is not a claim that fitted regression contrasts, uncertainty intervals, or posterior averages must be ordered.

\subsection{Joint posterior predictive completion}

The joint parameter uncertainty must be shared across participants. Conditional on one draw $\left(\bm\theta,\bm v\right)$, the missing latent vectors for individual participants are independent and have the Gaussian laws in \eqref{eq:conditionalnormal}. The resulting completed outcomes are their coordinatewise transformations in \eqref{eq:completion}. Posterior predictive sampling integrates the product of these conditional laws for individual participants over the \emph{joint} posterior in \eqref{eq:posterior}. Taking separate parameter draws for each participant would instead integrate each law individually before multiplying, and would discard the shared parameter uncertainty.

Reusing the same missing latent vector across rules couples the completed outcomes under the different rules without altering any individual rule's distribution. No information about a sensitivity weight is fed back into fitting the model to the observed data.

\section{Target under completion law and inference after imputation}
\label{app:inference}

\subsection{Population completion law}

Using the history and kernel defined in \autoref{sec:analysis}, write the completed law as
\begin{equation}
P_{\bm\theta,\bm\omega}
\left(\mathrm{d}\bm x,\mathrm{d}a,\mathrm{d}\mathcal h,\mathrm{d}\bm y_{\mathcal M}\right)
=
P_{\mathrm{obs}}\left(\mathrm{d}\bm x,\mathrm{d}a,\mathrm{d}\mathcal h\right)
K_{\bm\theta,\bm\omega}
\left(\mathrm{d}\bm y_{\mathcal M}\middle|\mathcal h,a,\bm x\right).
\label{eq:completedlaw}
\end{equation}
Recorded outcomes are copied from $\mathcal h$, and missing outcomes are supplied by the kernel. In particular, let
$m_{\bm\theta,\bm\omega}\left(\mathcal h,a,\bm x\right)$ be the mean of the completed final outcome under this kernel; it equals $y_J$ whenever the final outcome is observed. The conditional mean within each arm in \eqref{eq:estimand} is
\begin{equation}
\E_{P_{\bm\theta,\bm\omega}}
\left(Y_J\middle|A=a,\bm X=\bm x\right)
=
\int m_{\bm\theta,\bm\omega}\left(\mathcal h,a,\bm x\right)
\,P_{\mathrm{obs}}\left(\mathrm{d}\mathcal h\middle|A=a,\bm X=\bm x\right).
\label{eq:completedmean}
\end{equation}
This expression averages over the distribution of histories and observation patterns within each arm before standardizing over $P_X$. The fitted marginal mean alone omits that integration. Moreover, the working contribution $L_i\left(\bm\theta\right)$ under ignorability is not asserted to equal the actual distribution of recorded outcomes conditional on their observation pattern.

\subsection{Standardization and variance after completion}

Write $\widehat{\bm\gamma}$ for the ordinary least squares coefficient vector in \eqref{eq:analysis}, ordered as in $\bm w_i$. Averaging its fitted arm difference over the empirical baseline distribution gives
\begin{equation}
\frac1n\sum_{i=1}^n
\left\{\widehat\gamma_A+
\widetilde{\bm b}_i^\top\widehat{\bm\gamma}_{Ab}\right\}
=\widehat\gamma_A,
\label{eq:standardization}
\end{equation}
because the centered features sum to zero. This is an algebraic identity, independent of the adequacy of the working linear conditional mean.

For a given completed dataset, let $\widehat e_i$ be the least squares residual and
$\ell_i=\bm w_i^\top\left(\bm W^\top\bm W\right)^{-1}\bm w_i$ its leverage, with $\ell_i<1$. Let $\bm e_A\in\mathbb R^{p_{\mathrm a}}$ select the treatment coefficient, with the second entry equal to one and all other entries zero. The coefficient HC3 variance is
\begin{equation}
U_{\mathrm{HC3}}=\bm e_A^\top
\left(\bm W^\top\bm W\right)^{-1}
\left\{\sum_{i=1}^n
\bm w_i\bm w_i^\top\frac{\widehat e_i^2}{\left(1-\ell_i\right)^2}
\right\}
\left(\bm W^\top\bm W\right)^{-1}\bm e_A.
\label{eq:hc}
\end{equation}
This quantity does not include the sampling variability of the empirical baseline mean used to center the treatment interactions. Define the sample covariance of the adjustment features and the variance used for the population contrast by
\begin{equation}
\begin{aligned}
\widehat{\bm\Sigma}_b
&=\frac{1}{n-1}\sum_{i=1}^n
\widetilde{\bm b}_i\widetilde{\bm b}_i^\top,\\
U
&=U_{\mathrm{HC3}}+
\frac{1}{n}\widehat{\bm\gamma}_{Ab}^{\top}
\widehat{\bm\Sigma}_b\widehat{\bm\gamma}_{Ab}.
\end{aligned}
\label{eq:standardizedvariance}
\end{equation}
The interaction coefficients estimate the difference between the arm-specific linear projection slopes. Under independent sampling and complete randomization, with a limiting treatment proportion in $\left(0,1\right)$, fixed-dimensional adjustment features, nonsingular population design matrices, and suitable finite moments, the additional term estimates the first-order variance contribution from empirical standardization~\cite{negi2021}. Linear projection orthogonality makes this contribution uncorrelated, to first order, with the residual contributions estimated by the coefficient sandwich variance. This argument does not require a correctly specified linear conditional mean.

For one adjustment feature, the additional term is its sample variance multiplied by the squared fitted interaction coefficient and divided by $n$. It is nonnegative and vanishes when the fitted interaction coefficients are zero. The same formula is applied separately in every completed dataset and to the complete outcomes used as simulation benchmarks. The design must have full rank and sufficient residual degrees of freedom. HC3 retains its leverage adjustment for finite samples, while the standardization contribution has an asymptotic justification; neither establishes finite-sample calibration of the entire imputation and analysis procedure.

\subsection{Barnard-Rubin degrees of freedom}

For $T>0$, define the estimated fraction of total variance due to missingness as
$f_{\mathrm{mis}}=\left(1+1/M\right)B/T$. The adjusted degrees of freedom are
\begin{equation}
\begin{aligned}
\nu_{\mathrm{old}}&=\frac{M-1}{f_{\mathrm{mis}}^2},\\
\nu_{\mathrm{obs}}&=
\frac{\nu_{\mathrm{com}}+1}{\nu_{\mathrm{com}}+3}
\nu_{\mathrm{com}}\left(1-f_{\mathrm{mis}}\right),\\
\nu&=\left(\nu_{\mathrm{old}}^{-1}
+\nu_{\mathrm{obs}}^{-1}\right)^{-1}.
\end{aligned}
\label{eq:degreesfreedom}
\end{equation}
For $B=0$ and $T>0$, the limit is $\nu_{\mathrm{old}}=\infty$ and $\nu=\nu_{\mathrm{obs}}$. If the final outcome is fully observed, the regression analysis is returned directly, with variance $U$ from \eqref{eq:standardizedvariance} and degrees of freedom $\nu_{\mathrm{com}}$. These degrees of freedom provide a finite-sample $t$ approximation for inference on the contrast. A zero total variance produces an interval of zero width and is explicitly flagged as degenerate. An invalid regression design is reported as an error.

\begingroup
\interlinepenalty=10000

\endgroup
\label{LastMainPage}

\StartSupplementaryMaterial
\fancyfoot[C]{\small Page \thepage\ of \pageref*{LastPage}}
\section{Dataset preparation and timing audit}
\label{supp:data}

The application uses the public EXALT consumption data organized by scheduled visits, as summarized in \autoref{tab:motivation} of the main manuscript~\cite{exaltdata2022}. Raw files and participant identifiers are preserved. Repository instructions, published group sizes, and baseline summaries identify the groups as placebo (65 participants) and exenatide (62), despite a contradictory figure caption in the publication.

Timing screening excludes an amount when the metadata indicate a final assessment before week~26, the nominal visit follows the last regular assessment, and the nominal and final assessment weeks differ. This excludes 18 positive amounts: ten at week~12 and eight at week~20. The rule uses exact week matching without a tolerance window; three exclusions involve differences of only one week.

The amount at week~26 for participant 46 is also excluded because its timing cannot be corroborated from the metadata; this does not establish that the recorded visit is incorrect. A suggested correspondence between identifiers 46 and 56 is not imposed because other source files contain them as distinct records. \autoref{tab:preparation} summarizes all 19 exclusions and the retained observations.

\begin{table}[ht]
\caption{Exclusions based on assessment timing and retained EXALT observations.}
\label{tab:preparation}
\centering
\small
\setlength{\tabcolsep}{5pt}
\begin{tabular}{@{}S[table-format=2.0]S[table-format=2.0]S[table-format=3.0]S[table-format=2.0]S[table-format=2.0]@{}}
\toprule
{\TableHeading{Week}} & {\TableHeading{Excluded}} & {\TableHeading{Observed}} & {\TableHeading{Missing}} & {\TableHeading{Zeros}}\\
\midrule
4 & 0 & 112 & 15 & 19\\
12 & 10 & 85 & 42 & 12\\
20 & 8 & 61 & 66 & 8\\
26 & 1 & 56 & 71 & 10\\
\bottomrule
\end{tabular}
\par\smallskip
\begin{minipage}{\textwidth}
\footnotesize\justifying
Each visit has 127 scheduled positions. Missing counts include excluded values; zeros are a subset of retained observations. All exclusions concern positive amounts.
\end{minipage}
\end{table}

Of the 194 missing positions, 193 belong to final missing sequences, and one is intermittent. Fourteen participants have no retained follow-up; their treatment assignment and baseline covariates are retained, but they contribute no outcome information to the likelihood.

The released metadata lack verified medication discontinuation dates, actual numbers of recorded days, and identifiers and dates for the two reported deaths. Last assessment dates are therefore not treated as dates of treatment discontinuation. Source notes also identify possible overlap of recall windows for two participants. Timing screening remains an analysis convention: it may change the observed outcome distribution and does not verify assessment dates or resolve informative missingness. The exclusions also advance the operational trigger by one scheduled visit for each affected participant, so the sensitivity results are conditional on the timing convention. \autoref{sec:applicationspecification} states the hypothetical survival strategy.

\section{Posterior implementation and verification}
\label{supp:computation}

R prepares the data, manages chains, and summarizes results. Likelihood evaluation, posterior transitions, and repeated imputation use C++ routines called from R through \texttt{Rcpp} and \texttt{RcppArmadillo}~\cite{rcpp2011,rcpparmadillo2014}. The primary numerical coordinates are the two coefficient blocks, the transformed shapes $\bm\lambda$, the transformed dependence parameter, and the auxiliary variables for observed zeros. The three Metropolis blocks and their acceptance probabilities are specified in \autoref{app:likelihood}; coefficients for positive amounts and shapes for each visit are updated together. Proposal adaptation is confined to the initial adaptive phase, after which the Metropolis proposals are fixed.

For the proposal in \eqref{eq:blockproposal}, set $s_b=c_{d_b}\exp\left(\ell_b\right)$, where $c_{d_b}=2.38/\sqrt{d_b}$ for a multivariate block and $c_1=1$. Initially, $\ell_b=0$. Every 50 adaptive iterations, update the log scale using
\begin{equation}
\ell_b\leftarrow\max\left[-4,\min\left\{3,
\ell_b+2\min\left(0.5,a^{-1/2}\right)\left(\widehat a_{ba}-a_b^\star\right)
\right\}\right],
\label{eq:proposaladaptation}
\end{equation}
where $a=1,2,\ldots$ counts adaptation updates, $\widehat a_{ba}$ is the acceptance fraction for block $b$ in that window, and the target $a_b^\star$ is 0.234 for multivariate blocks and 0.44 for a scalar block. After 500 adaptive iterations, the covariance proposal uses $0.95\bm S_b+0.05\bm C_{b,0}$, where $\bm S_b$ is the empirical covariance of that block over the adaptive iterations so far and $\bm C_{b,0}$ is its initial covariance. Eigenvalues are restricted to $\left[10^{-6},4\right]$ to maintain numerical stability. These bounds concern proposal tuning, not the support of the statistical parameters.

For the application, initial coefficient values come from logistic and gamma regressions fitted to the observed outcomes under working independence. With the fitted positive means fixed, each visit's initial shape maximizes its marginal gamma likelihood over log shapes from $-5$ to $5$. This search interval is used only for initialization. Initial covariance matrices use the regression covariance estimates, with independent variances of 0.02 for the shape coordinates; their eigenvalues are restricted to $\left[10^{-4},2\right]$.

For the simulations, initial values are obtained by optimizing the marginal log likelihoods under working independence together with the specified normal log priors. The coefficients for the positive amounts and the transformed shape parameters are optimized jointly using BFGS. Initial proposal covariances are obtained from regularized inverse Hessians.

In both implementations, the initial dependence proposal variance on the logit scale is 0.15. Each chain starts with independent $\Normal_1\left(0,0.25^2\right)$ perturbations of the coefficient and shape coordinates, a distinct correlation starting value equally spaced from $-0.6$ to $0.8$, mapped to $\zeta$, and zero auxiliaries initialized independently from the uniform distribution on $\left(0,1\right)$.

For a zero observation, the likelihood is evaluated on the fixed unit auxiliary interval, as in \eqref{eq:augmented}. Two Gibbs sweeps update its truncated normal coordinates after each set of updates to the parameter blocks. Positive CDF and survival probabilities are calculated on logarithmic scales when necessary. Numerical endpoint handling is used to evaluate mathematically defined limits, rather than imposing an arbitrary clipping threshold on all probabilities. Conditional Gaussian calculations use matrix factorizations and linear solves. Continuation restores the last parameter vector, zero auxiliaries, frozen proposal factors, and state of the random number generator, so additional blocks continue the existing chains without restarting adaptation.

Double precision limits the evaluation of very small gamma shapes, with shape underflow at approximately $\lambda_j=3.31$ and possible scale overflow earlier. Proposals outside the numerical domain are rejected despite the untruncated prior, which may matter when shapes are weakly identified. Numerical verification covers visits without observed positives and gamma quantile recovery. In the application, the transformed shape parameters ranged from $-0.515$ to $-0.028$ across all retained draws, well below the approximate underflow threshold of 3.31. No numerical proposal failures were recorded. These checks do not establish that posterior mass outside the numerical domain is negligible.

The chain controller evaluates successive blocks of a fixed length. Blocks before the first satisfying the chosen $\widehat R\leq1.05$ criterion are treated as additional warmup. The passing block and all later draws are retained, and cumulative diagnostics require $\widehat R\leq1.05$ together with bulk and tail effective sample sizes of at least 400 for every monitored quantity. If no screening block passes, the latest block is summarized with a flag. The default maximum is five continuation blocks per stage. A fit reaching a limit is reported with its diagnostics and a flag; it is not silently discarded. These thresholds are implementation choices, while the definitions of rank-normalized $\widehat R$ and effective sample sizes follow the cited diagnostic methodology~\cite{vehtari2021}.

Numerical verification includes independent R and C++ likelihood calculations, all observation patterns in an example with four visits and unequal shapes, evaluations in the extreme tails, checks of priors after transformation, selected comparisons with numerical integration, and reproducible chain continuation. The completion checks cover conditional CDF recovery, preservation of observed values, ordering under paired draws, independent regression calculations and HC3 variances augmented for empirical standardization, Rubin quantities, and checkpoint reuse. A fitted synthetic example exercises the complete workflow.

\section{Monte Carlo precision after imputation}
\label{supp:precision}

The analysis series retain their chain identities. For each sensitivity rule, convergence diagnostics are evaluated for the estimates from the imputed datasets and the quantities entering Rubin's total variance. The Monte Carlo standard error of $\overline\Delta$ is estimated from the multichain series $\widehat\Delta_r$, accounting for serial dependence. It is compared with the inferential standard error $\sqrt T$; these quantities measure different sources of uncertainty.

A useful first-order series for assessing Monte Carlo error in $T$ is
\begin{equation}
\mathcal V_r=
U_r+
\left(1+\frac1M\right)\frac{M}{M-1}
\left(\widehat\Delta_r-\overline\Delta\right)^2.
\label{eq:varianceprecision}
\end{equation}
Its sample mean equals the Rubin total variance $T$ in \eqref{eq:rubin}. A multichain variance estimate for that mean provides a first-order Monte Carlo standard error, with the empirical center $\overline\Delta$ held fixed in constructing the series. The implemented precision targets are a Monte Carlo standard error below 5\% of $\sqrt T$ for $\overline\Delta$ and below 5\% of $T$ for the total variance. A failure prompts continuation or an explicit precision flag.

\section{Simulation generation and evaluation}
\label{supp:simulation}

\subsection{Observed histories and distributions of complete outcomes}

The simulation used the parameters in \eqref{eq:simparameters}, with fixed generating coefficients across replicates. Each trial contained exactly $n/2$ participants in each arm, allocated by a random permutation independently of the baseline covariates. The generated $X_i$ remained standardized using the population mean and standard deviation in the imputation model; empirical centering was used only in the analysis of the imputed datasets.

Draw $\bm Z_i$ as in \eqref{eq:copula}, set $U_{ij}=\Phi\left(Z_{ij}\right)$, and define the continuation candidate $Y_{ij}^{\mathrm C}=Q_{ij}\left(U_{ij}\right)$. Among participants still observed before visit $j$, generate dropout with probability
\begin{equation}
\Prb\left(D_i=j\middle|D_i\geq j,A_i,X_i,
\bm Y_{i,1:\left(j-1\right)}^{\mathrm C}\right)
=\expit\left(a_j+0.20A_i+0.25X_i+0.40L_{i,j-1}\right),
\label{eq:simdropout}
\end{equation}
where $L_{i,0}=0$ and $L_{i,j-1}=\log\left(1+Y_{i,j-1}^{\mathrm C}/s_Y\right)$ for $j>1$. No earlier outcome is required at the first visit. Set $D_i=4$ when all three visits are observed. Decisions stop at dropout, so only the retained prefix influences the observation process.

For cumulative missingness targets $d_j$ from \autoref{tab:simulation}, with $d_0=0$, calibrate the intercepts sequentially by solving
\begin{equation}
\E\left[
\ind\left\{D_i\geq j\right\}
\expit\left(a_j+0.20A_i+0.25X_i+0.40L_{i,j-1}\right)
\right]=d_j-d_{j-1}.
\label{eq:simcalibration}
\end{equation}
Calibration used an independent population calculation, averaging over balanced treatment allocation and the preceding observation decisions. The intercepts were fixed across replicates. Scenarios M1 and M2 share the same population targets and therefore the same intercepts. Achieved fractions and calibration uncertainty were recorded; no dropout intercepts are needed for C1.

Let $\bm g=\left(g_0,g_+\right)\in\Omega$ denote a generating borrowing rule, to distinguish it from the rule $\bm\omega$ used for analysis. Define
\begin{equation}
Y_{ij}^{\bm g}=
\begin{cases}
Y_{ij}^{\mathrm C},&j<D_i,\\
Q_{ij}^{\left(\bm g\right)}\left(U_{ij}\right),&j\geq D_i,
\end{cases}
\qquad
\mathcal O_i=\left\{j:j<D_i\right\}.
\label{eq:simgeneration}
\end{equation}
Here, $Q_{ij}^{\left(\bm g\right)}$ uses \eqref{eq:borrowing} with $\delta_{ij}=1$ for the missing tail and the generating coefficients. The same latent vector is retained when changing $\bm g$. Because dropout depends only on the observed prefix, conditioning on that prefix and its observation pattern gives the completion construction in \autoref{sec:completion}, after integrating the latent positions of observed zeros. Future latent scores are not drawn independently of the retained history.

All nine generating rules give identical observed datasets within a replicate. Consequently, one posterior distribution given the observed data can be used to analyze every $\bm\omega\in\Omega$ and compare those estimates with the targets under each $\bm g$. True latent scores, hidden outcomes, and generating parameter values were not supplied to the fitting or imputation procedures. Participants with no observed follow-up remain in the analysis.

\subsection{Population targets and benchmark using complete outcomes}

For each generating rule, the target is
\begin{equation}
\Delta_{\bm g}
=\E\left(Y_{i3}^{\bm g}\middle|A_i=1\right)
-\E\left(Y_{i3}^{\bm g}\middle|A_i=0\right),
\label{eq:simtruth}
\end{equation}
where both expectations average over the same $\Normal_1\left(0,1\right)$ baseline distribution and the histories and dropout process within each arm. This is \eqref{eq:estimand} specialized to the generating law, rather than a contrast conditional on the realized sample. In particular, the contrast in one complete simulated trial is not the population truth.

Population targets were evaluated independently of the fitted model using one million paired participants in 20 batches of 50,000. Paired evaluations of the two arms shared baseline values and latent scores. Conditional on these quantities, the dropout indicators were integrated out analytically: the outcome under continuation and the outcome under the selected borrowing rule were weighted by the probabilities of remaining observed and dropping out by the final visit. The reference outcome is unchanged by borrowing. Averaging these contrasts over the generator population therefore marginalizes over baseline covariates, latent outcomes, and the dropout mechanism. The batches quantify numerical uncertainty in each target. The resulting Monte Carlo standard errors satisfied both precision criteria: at most 5\% of the simulation study's Monte Carlo error for bias, and at most 0.001 outcome units.

For continuation and for C1, one-dimensional normal quadrature of $\left(1-\pi_{i3}\right)m^+_{i3}$ provides an independent check of each arm mean. Under no missingness, all generating and analysis rules must coincide. A further validation setting with both treatment coefficients equal to zero must yield zero population contrast for every rule, even when treatment enters the dropout mechanism.

For each replicate and generating rule, we also analyzed the complete outcomes before masking, using the same working regression for the outcome at the final visit and HC3 variance augmented for empirical standardization in \eqref{eq:standardizedvariance}. This benchmark distinguishes the behavior of the working regression from the additional effects of missingness and imputation. Matched evaluation compares the estimate under $\bm\omega$ with $\Delta_{\bm\omega}$; comparison with $\Delta_{\bm g}$ when $\bm g\ne\bm\omega$ describes assumption mismatch.

\subsection{Fitting, numerical controls, and reporting}

The model for three visits has 14 outcome parameters: three intercepts and two slopes in each marginal component, one gamma shape for each visit, and one correlation. Auxiliary variables for observed zeros add latent coordinates. The fitted model uses the priors in \autoref{sec:computation}.

Each fit used four chains, 8000 initial adaptive iterations per chain, and continuation blocks of 4000 draws. The design matrix for the analysis of each imputed dataset has four columns, giving $\nu_{\mathrm{com}}=n-4$. All retained posterior draws contributed to imputation and pooling. The convergence policy in \autoref{supp:computation} and precision checks in \autoref{supp:precision} were used. When no outcomes are missing, an analysis summary that is constant across posterior draws was treated as having zero Monte Carlo variation, rather than as a convergence failure. Coverage of posterior intervals for fixed parameters is reported separately from coverage of the Rubin intervals.

For a rule, let $R_{\mathrm v}$ denote the number of replicates with valid numerical results, $\widehat\Delta_b$ their pooled estimates, and $T_b$ their Rubin variances, indexed by $b=1,\ldots,R_{\mathrm v}$. Let $\widehat s$ denote the empirical standard deviation of the estimates. In addition to bias and root mean squared error, we calculated $\widehat s$, $\left\{R_{\mathrm v}^{-1}\sum_b T_b\right\}^{1/2}$, the ratio $\left(R_{\mathrm v}^{-1}\sum_b T_b\right)/\widehat s^2$, coverage, and interval width. For estimated coverage $\widehat p$, the Monte Carlo standard errors are
\begin{equation}
\operatorname{MCSE}\left(\widehat p\right)
=\sqrt{\frac{\widehat p\left(1-\widehat p\right)}{R_{\mathrm v}}},
\qquad
\operatorname{MCSE}\left(\widehat{\operatorname{bias}}\right)
=\frac{\widehat s}{\sqrt{R_{\mathrm v}}}.
\label{eq:simprecision}
\end{equation}
These quantify uncertainty among numerically evaluable replicates; any computational failures require separate accounting.

The reporting procedure retained finite estimates from any diagnostically flagged fits and recorded failures without replacing the generated datasets. The \SimTotalFits{} fits produced \SimFlaggedFits{} diagnostic flags and \SimFailedFits{} numerical failures. Each chain retained between \SimRetainedDrawsMin{} and \SimRetainedDrawsMax{} draws. The largest $\widehat R$ was \SimMaxRhat{}, and the minimum bulk and tail effective sample sizes were approximately \SimMinBulkEss{} and \SimMinTailEss{}, respectively. Across imputation rules, the largest MCSE for the pooled contrast was \SimPointMcseFractionMax\% of its inferential standard error; the corresponding maximum for the estimated variance was \SimVarianceMcseFractionMax\% of that variance. The maximum MCSE of a population target was \SimTruthMcseMax{} outcome units.

\subsection{Uncertainty after imputation and assumption mismatch}
\label{supp:simulationuncertainty}

Rubin intervals under matched assumptions had empirical coverage from \SimIncompleteCoverageMin\% to \SimIncompleteCoverageMax\% in M1--M3 (\autoref{tab:simulationcoverage}). Under full reference borrowing, the mean Rubin variance was between \SimJtwoRVarianceRatioMin{} and \SimJtwoRVarianceRatioMax{} times the empirical variance. In contrast, coverage for the same final visit regression applied to complete outcomes ranged from \SimCompleteCoverageMin\% to \SimCompleteCoverageMax\%. Thus, the conservative intervals after imputation cannot be attributed simply to analyzing only the final visit. The evaluated procedure does not reproduce nominal 95\% coverage in these settings. At the present replicate count, the MCSE at 95\% coverage is approximately \SimCoverageMcseNominal{} percentage points.

Mismatched assumptions changed the relationship between an estimate and the generating target, although the observed dataset and fitted posterior were unchanged. In M2, full reference borrowing when continuation generated the missing outcomes gave bias $\SimBorrowingWhenContinuationBiasMtwo$ (MCSE $\SimBorrowingWhenContinuationMcseMtwo$); continuation when full reference borrowing was true gave bias $\SimContinuationWhenBorrowingBiasMtwo$ (MCSE $\SimContinuationWhenBorrowingMcseMtwo$). The corresponding biases in M3 were $\SimBorrowingWhenContinuationBiasMthree$ and $\SimContinuationWhenBorrowingBiasMthree$. These comparisons illustrate the consequences of assumptions that the observed data cannot distinguish. The outcome margins and dependence family were correctly specified throughout; varying the completion rule does not assess robustness to misspecification of those families.

\FloatBarrier
\begin{table}[p]
\caption{Calibration of uncertainty for the final mean contrast under matched generating and imputation assumptions, with 300 datasets per scenario.}
\label{tab:simulationcoverage}
\centering
\begingroup
\small
\setstretch{1}
\setlength{\tabcolsep}{5pt}
\renewcommand{\arraystretch}{1.04}
\begin{tabular}{@{}S[table-format=1.1]S[table-format=1.1]S[table-format=1.3]S[table-format=1.3]S[table-format=1.2]S[table-format=3.1]S[table-format=3.1]@{}}
\toprule
 &  &  &  &  &  & {\TableHeading{Benchmark}} \\
{\TableHeading{$\omega_0$}} & {\TableHeading{$\omega_+$}} & {\TableHeading{ESD}} & {\TableHeading{ASE}} & {\TableHeading{VR}} & {\TableHeading{CP (\%)}} & {\TableHeading{CP (\%)}} \\
\midrule
\multicolumn{7}{@{}l}{\TableHeading{C1: $n=200$; 0\% missing at the final visit}}\\
{All} & {All} & 0.154 & 0.146 & 0.90 & 92.7 & 92.7 \\
\addlinespace[5pt]
\multicolumn{7}{@{}l}{\TableHeading{M1: $n=200$; 40\% missing at the final visit}}\\
0.0 & 0.0 & 0.141 & 0.173 & 1.51 & 98.7 & 96.7 \\
0.5 & 0.0 & 0.136 & 0.173 & 1.62 & 99.0 & 96.7 \\
1.0 & 0.0 & 0.132 & 0.173 & 1.72 & 99.3 & 97.0 \\
0.0 & 0.5 & 0.124 & 0.174 & 1.95 & 99.7 & 96.3 \\
0.5 & 0.5 & 0.118 & 0.174 & 2.18 & 99.7 & 96.7 \\
1.0 & 0.5 & 0.113 & 0.174 & 2.36 & 100.0 & 96.7 \\
0.0 & 1.0 & 0.108 & 0.179 & 2.73 & 100.0 & 96.3 \\
0.5 & 1.0 & 0.101 & 0.180 & 3.20 & 100.0 & 96.7 \\
1.0 & 1.0 & 0.096 & 0.181 & 3.59 & 100.0 & 96.7 \\
\addlinespace[5pt]
\multicolumn{7}{@{}l}{\TableHeading{M2: $n=300$; 40\% missing at the final visit}}\\
0.0 & 0.0 & 0.122 & 0.139 & 1.28 & 97.3 & 93.7 \\
0.5 & 0.0 & 0.119 & 0.138 & 1.36 & 97.7 & 93.3 \\
1.0 & 0.0 & 0.116 & 0.138 & 1.42 & 97.7 & 93.7 \\
0.0 & 0.5 & 0.107 & 0.139 & 1.69 & 100.0 & 93.7 \\
0.5 & 0.5 & 0.102 & 0.139 & 1.86 & 100.0 & 93.7 \\
1.0 & 0.5 & 0.099 & 0.140 & 2.00 & 100.0 & 93.7 \\
0.0 & 1.0 & 0.092 & 0.144 & 2.46 & 100.0 & 93.7 \\
0.5 & 1.0 & 0.086 & 0.144 & 2.82 & 100.0 & 93.7 \\
1.0 & 1.0 & 0.082 & 0.145 & 3.15 & 100.0 & 93.7 \\
\addlinespace[5pt]
\multicolumn{7}{@{}l}{\TableHeading{M3: $n=200$; 55\% missing at the final visit}}\\
0.0 & 0.0 & 0.144 & 0.179 & 1.55 & 99.0 & 94.7 \\
0.5 & 0.0 & 0.137 & 0.178 & 1.70 & 99.0 & 95.0 \\
1.0 & 0.0 & 0.132 & 0.178 & 1.82 & 99.3 & 95.0 \\
0.0 & 0.5 & 0.118 & 0.178 & 2.27 & 100.0 & 95.0 \\
0.5 & 0.5 & 0.109 & 0.178 & 2.66 & 100.0 & 95.0 \\
1.0 & 0.5 & 0.103 & 0.179 & 3.01 & 100.0 & 94.7 \\
0.0 & 1.0 & 0.094 & 0.185 & 3.85 & 100.0 & 94.3 \\
0.5 & 1.0 & 0.083 & 0.186 & 5.00 & 100.0 & 94.3 \\
1.0 & 1.0 & 0.077 & 0.188 & 6.04 & 100.0 & 94.3 \\
\bottomrule
\end{tabular}
\par\smallskip
\begin{minipage}{\linewidth}
\footnotesize\justifying
The borrowing weights and scenarios are defined in \autoref{tab:simulationimputation}. ESD is the empirical standard deviation of pooled estimates; ASE is the square root of the mean estimated variance; VR is the mean estimated variance divided by ESD$^2$. CP is empirical coverage of the 95\% Rubin interval, using HC3 variances augmented for empirical covariate standardization and Barnard--Rubin degrees of freedom. Benchmark CP applies the same final visit regression to the corresponding complete outcomes, including those concealed by dropout. For an estimated coverage proportion $\widehat p$, the Monte Carlo standard error is $100\sqrt{\widehat p\left(1-\widehat p\right)/300}$ percentage points, approximately 1.3 at 95\% coverage. Coverage of 100\% means that all 300 intervals contained the target in this finite simulation; it does not establish population coverage of 100\%.
\end{minipage}
\endgroup
\end{table}

\FloatBarrier

\section{Application specifications, numerical results, and model checks}
\label{supp:application}

The application uses a separate intercept for each visit and common treatment and baseline coefficients in each component. The baseline predictor is
$\left\{\log\left(1+\text{baseline grams}\right)-\overline L\right\}/s_L$,
where $\overline L$ and $s_L$ are the sample mean and standard deviation of the baseline amounts after log transformation across all 127 participants. The outcome scale is $s_Y=1000$ grams. The scheduled weeks~$\left(4,12,20,26\right)$ correspond to visit indices $\left(1,2,3,4\right)$ in \eqref{eq:correlation}; elapsed week gaps do not enter the correlation matrix.

The application uses the priors in \autoref{sec:computation}. The fit uses four chains, 8000 initial adaptive iterations per chain, and continuation blocks of 4000 draws. All retained draws contribute to posterior summaries, imputation, and predictive checks. The 17 outcome parameters comprise six coefficients in each component, four shapes, and one correlation; the Metropolis block dimensions are therefore 6, 10, and 1. Diagnostics monitor 38 parameters and summaries under the stopping criteria in \autoref{supp:computation}. The analysis of each imputed dataset uses one baseline adjustment feature, so that $p_{\mathrm a}=4$ and $\nu_{\mathrm{com}}=123$. The working analysis does not explicitly incorporate the trial's randomization strata~\cite{exalt2022}, so no calibration specific to that allocation scheme is claimed for its approximate intervals.

\subsection{Posterior summaries and numerical precision}

Each of the \ApplicationChains{} chains retained two blocks of 4000 draws, giving \num[group-digits=integer]{\CompletionsPerRule} draws in total. Across the \ApplicationMonitoredQuantities{} monitored quantities, the largest $\widehat R$ was $\MaximumFitRhat$, and the minimum bulk and tail effective sample sizes were approximately \MinimumFitBulkEss{} and \MinimumFitTailEss{}, respectively. \autoref{tab:model} reports the treatment ratios, the four gamma shapes, and the adjacent latent correlation. The posterior median shapes imply greater relative dispersion at the later visits than at week~4, although the posterior intervals for the shapes overlap.

Each borrowing rule used one completion per retained posterior draw. Diagnostics for the imputed analysis summaries gave a maximum $\widehat R$ of $\MaximumRbmiRhat$ and minimum bulk and tail effective sample sizes of approximately \MinimumRbmiBulkEss{} and \MinimumRbmiTailEss{}. The largest Monte Carlo standard error of a pooled contrast was \MaximumPointMcsePercent\% of its inferential standard error; the corresponding maximum for the estimated total variance was \MaximumVarianceMcsePercent\% of that variance. All nine rules met the numerical criteria. The wide Rubin intervals in \autoref{tab:rbmi} therefore reflect the inferential variance calculation, rather than inadequate Monte Carlo precision. Their repeated-sampling behavior is assessed separately in \autoref{supp:simulationuncertainty}.

\begin{table}[tbp]
\caption{Selected posterior summaries for the EXALT gamma copula model fitted to the observed data.}
\label{tab:model}
\centering
\begingroup
\small
\setlength{\tabcolsep}{5pt}
\begin{tabular}{@{}lS[table-format=1.2]S[table-format=1.2]S[table-format=1.2]@{}}
\toprule
 & & \multicolumn{2}{c@{}}{\TableHeading{95\% credible interval}}\\
\cmidrule(l){3-4}
{\TableHeading{Quantity}} & {\TableHeading{Median}} & {\TableHeading{Lower}} & {\TableHeading{Upper}}\\
\midrule
Abstinence odds ratio & 1.89 & 0.92 & 3.98 \\
Positive mean ratio & 0.92 & 0.70 & 1.19 \\
Gamma shape at week~4 & 1.56 & 1.24 & 1.98 \\
Gamma shape at week~12 & 1.19 & 0.93 & 1.51 \\
Gamma shape at week~20 & 1.16 & 0.87 & 1.54 \\
Gamma shape at week~26 & 1.21 & 0.88 & 1.68 \\
Adjacent latent correlation & 0.85 & 0.80 & 0.89 \\
\bottomrule
\end{tabular}
\par\smallskip
\begin{minipage}{\textwidth}
\footnotesize\justifying
Intervals are equal-tailed posterior intervals. Treatment ratios compare exenatide with placebo at the same visit and baseline consumption. Gamma shapes vary by visit and are shared across treatments. The correlation is on the latent Gaussian scale between adjacent scheduled visits. All retained posterior draws contribute to these summaries.
\end{minipage}
\endgroup
\end{table}

\FloatBarrier

\subsection{Posterior predictive assessment}

Posterior predictive assessment used one joint replicate per retained draw at the observed treatment and baseline values. Each replicate was masked to the retained observation positions before calculating the summaries. The checks compared zero percentages, positive medians and 90th percentiles, and overall means and maxima, both pooled and by treatment arm. Dependence checks used Spearman correlations for available pairs, correlations restricted to two positive amounts, and the probability of a zero at the next visit given a zero at the preceding visit. \autoref{tab:applicationpredictive} gives the pooled marginal comparisons; \autoref{tab:applicationdependence} gives the dependence comparisons. The accompanying code exports the summaries by treatment arm as well.

All \ApplicationPredictiveWithin{} of the \ApplicationPredictiveSummaries{} observed summaries fell within their respective pointwise 95\% predictive ranges. Those ranges were broad and derived from the same data used for fitting, so this agreement should not be interpreted as a calibrated goodness-of-fit test. The model tended to predict higher positive 90th percentiles at all four visits and higher overall means at the later visits. At week~26, the pooled positive 90th percentile was \ApplicationFinalTailObserved{}~g, compared with a predictive median of \ApplicationFinalTailMedian{}~g and a 95\% predictive range of \ApplicationFinalTailLower{} to \ApplicationFinalTailUpper{}~g. These discrepancies qualify the assessment of the positive tail. If follow-up depends on earlier outcomes, applying the observed missingness pattern to new outcome trajectories does not reproduce that selection. Differences in predicted means or upper quantiles may therefore reflect selection as well as misspecification of the outcome distribution. Agreement at the observed positions also cannot validate the distributions assigned to missing outcomes.

\begin{table}[p]
\caption{Posterior predictive assessment of marginal summaries pooled across treatment arms in EXALT.}
\label{tab:applicationpredictive}
\centering
\begingroup
\small
\setlength{\tabcolsep}{5pt}
\sisetup{table-align-text-before=false,table-align-text-after=false}
\begin{tabular}{@{}S[table-format=2.0]S[table-format=4.1]S[table-format=4.1]@{\,}S[table-format={(}4.1{,}]@{\,}S[table-format=5.1{)}]@{}}
\toprule
{\TableHeading{Week}} & {\TableHeading{Observed}} & \multicolumn{3}{c@{}}{\TableHeading{Replicated (95\% range)}}\\
\midrule
\multicolumn{5}{@{}l}{\textit{Zero responses (\%)}}\\
4 & 17.0 & 17.9 & {(}9.8{,} & 28.6{)} \\
12 & 14.1 & 12.9 & {(}5.9{,} & 23.5{)} \\
20 & 13.1 & 9.8 & {(}3.3{,} & 23.0{)} \\
26 & 17.9 & 14.3 & {(}3.6{,} & 26.8{)} \\
\addlinespace[3pt]
\multicolumn{5}{@{}l}{\textit{Positive median (g)}}\\
4 & 1026.0 & 995.7 & {(}727.9{,} & 1330.0{)} \\
12 & 912.0 & 922.2 & {(}623.1{,} & 1316.0{)} \\
20 & 804.0 & 826.7 & {(}520.7{,} & 1245.9{)} \\
26 & 930.0 & 890.3 & {(}546.6{,} & 1379.6{)} \\
\addlinespace[3pt]
\multicolumn{5}{@{}l}{\textit{Positive 90th percentile (g)}}\\
4 & 2704.8 & 3205.2 & {(}2305.6{,} & 4552.6{)} \\
12 & 2995.2 & 3350.1 & {(}2267.8{,} & 5084.1{)} \\
20 & 2707.2 & 3061.5 & {(}1946.8{,} & 4912.7{)} \\
26 & 2202.0 & 3125.5 & {(}1962.9{,} & 5258.8{)} \\
\addlinespace[3pt]
\multicolumn{5}{@{}l}{\textit{Overall mean (g)}}\\
4 & 1222.5 & 1207.1 & {(}886.3{,} & 1621.2{)} \\
12 & 1203.1 & 1281.2 & {(}899.8{,} & 1826.3{)} \\
20 & 1058.6 & 1207.8 & {(}808.7{,} & 1792.8{)} \\
26 & 1000.8 & 1206.2 & {(}785.3{,} & 1853.1{)} \\
\addlinespace[3pt]
\multicolumn{5}{@{}l}{\textit{Maximum (g)}}\\
4 & 8400.0 & 8363.9 & {(}4698.5{,} & 18988.4{)} \\
12 & 7500.0 & 8895.6 & {(}4650.9{,} & 21791.2{)} \\
20 & 6576.0 & 7614.9 & {(}3816.6{,} & 18594.3{)} \\
26 & 5784.0 & 7272.0 & {(}3612.4{,} & 17596.7{)} \\
\addlinespace[3pt]
\bottomrule
\end{tabular}
\par\smallskip
\begin{minipage}{\textwidth}
\footnotesize\justifying
Replicated entries are posterior predictive medians, with the 2.5th and 97.5th percentiles in parentheses. Each retained posterior draw generates one joint set of outcomes at the observed baseline and treatment values. The observed missingness pattern is then imposed before calculating the summaries; the dropout process is not simulated. Positive summaries exclude zeros, whereas the overall mean includes them. Amounts are in grams over the intended preceding 30 days. These pointwise predictive ranges describe replicated statistics and are not confidence intervals for treatment effects.
\end{minipage}
\endgroup
\end{table}

\begin{table}[p]
\caption{Posterior predictive assessment of longitudinal associations in EXALT.}
\label{tab:applicationdependence}
\centering
\begingroup
\small
\setlength{\tabcolsep}{5pt}
\sisetup{table-align-text-before=false,table-align-text-after=false}
\begin{tabular}{@{}lS[table-format=3.2]S[table-format=3.2]@{\,}S[table-format={(}3.2{,}]@{\,}S[table-format=3.2{)}]@{}}
\toprule
{\TableHeading{Visit pair (weeks)}} & {\TableHeading{Observed}} & \multicolumn{3}{c@{}}{\TableHeading{Replicated (95\% range)}}\\
\midrule
\multicolumn{5}{@{}l}{\textit{Spearman correlation, all available pairs}}\\
4, 12 & 0.84 & 0.83 & {(}0.71{,} & 0.91{)} \\
4, 20 & 0.78 & 0.71 & {(}0.51{,} & 0.85{)} \\
4, 26 & 0.65 & 0.61 & {(}0.36{,} & 0.79{)} \\
12, 20 & 0.75 & 0.84 & {(}0.70{,} & 0.92{)} \\
12, 26 & 0.80 & 0.71 & {(}0.50{,} & 0.85{)} \\
20, 26 & 0.80 & 0.84 & {(}0.69{,} & 0.92{)} \\
\addlinespace[3pt]
\multicolumn{5}{@{}l}{\textit{Spearman correlation, both amounts positive}}\\
4, 12 & 0.78 & 0.80 & {(}0.66{,} & 0.89{)} \\
4, 20 & 0.82 & 0.69 & {(}0.46{,} & 0.84{)} \\
4, 26 & 0.67 & 0.59 & {(}0.31{,} & 0.78{)} \\
12, 20 & 0.83 & 0.81 & {(}0.65{,} & 0.90{)} \\
12, 26 & 0.74 & 0.68 & {(}0.44{,} & 0.83{)} \\
20, 26 & 0.80 & 0.81 & {(}0.64{,} & 0.90{)} \\
\addlinespace[3pt]
\multicolumn{5}{@{}l}{\textit{Zero at the next visit given zero at the preceding visit (\%)}}\\
4, 12 & 52.9 & 57.1 & {(}26.3{,} & 85.7{)} \\
12, 20 & 55.6 & 60.0 & {(}16.7{,} & 100.0{)} \\
20, 26 & 100.0 & 75.0 & {(}25.0{,} & 100.0{)} \\
\addlinespace[3pt]
\bottomrule
\end{tabular}
\par\smallskip
\begin{minipage}{\textwidth}
\footnotesize\justifying
Replicated summaries and ranges are defined in \autoref{tab:applicationpredictive}. Correlations use participants observed at both visits, either including zeros or restricted to two positive amounts. The final panel gives the percentage with a zero at the later visit among those with a zero at the earlier visit and both visits observed. A replicated percentage is omitted when its denominator is zero; the corresponding summaries use at least 99\% of the replicated datasets. These checks pool participants across treatment arms.
\end{minipage}
\endgroup
\end{table}

\FloatBarrier

\stopcontents[supplement]
\end{document}